\documentclass[lettersize,journal]{IEEEtran}
\usepackage{amsmath,amsfonts}
\usepackage{algorithmic}
\usepackage{algorithm}
\usepackage{array}
\usepackage[caption=false,font=normalsize,labelfont=sf,textfont=sf]{subfig}
\usepackage{textcomp}
\usepackage{stfloats}
\usepackage{url}
\usepackage{verbatim}
\usepackage{graphicx}
\usepackage{cite}
\usepackage{xcolor}
\usepackage{xurl}
\usepackage{hyperref}
\usepackage{booktabs} % table
\usepackage{multirow} % table
\usepackage{graphicx}  
\usepackage{siunitx}
\usepackage{capt-of}
\usepackage{mathtools}

\usepackage{xparse}
\ExplSyntaxOn
\NewDocumentCommand{\mat}{m m m}{%
  \seq_set_from_clist:Nn \l_tmpa_seq {#3}
  \begin{pmatrix}
    \int_step_inline:nn {#1} {
      \int_step_inline:nn {#2} {
        \seq_item:Nn \l_tmpa_seq { (##1-1)*#2+####1 }
        \int_compare:nNnT { ####1 } < { #2 } { & }
      }
      \int_compare:nNnT { ##1 } < { #1 } { \\ }
    }
  \end{pmatrix}
}
\ExplSyntaxOff

\let\oldeqref\eqref
\renewcommand{\eqref}[1]{Eq.~\oldeqref{#1}}

\begin{document}

\title{Accurate 3D Affine Transformations via \\Fourier-Domain Operations}

\author{Rahel M. Koch, Wenyi Li, Georg Gläser, Rainer Heintzmann

\thanks{December 18, 2026}%
%Manuscript received December 16, YYYY; revised Month DD, YYYY.}% 
\thanks{R. M. K. and R. H. are with the Institute of Physical Chemistry and the Abbe School of Photonics, Friedrich Schiller University Jena, Jena, Germany, and also with the Leibniz Institute of Photonic Technology (Leibniz-IPHT), Jena, Germany. R. H. is also with the Max Planck School of Photonics, Jena, Germany (e-mail: heintzmann@gmail.com, rahel.koch@uni-jena.de).
W. L. is with the Institute of Applied Physics and the Abbe Center of Photonics, Friedrich Schiller University Jena, Jena, Germany, and also with the Max Planck School of Photonics, Jena, Germany.
G. G. is with IMMS Institut für Mikroelektronik- und Mechatronik-Systeme gemeinnützige GmbH (IMMS GmbH), Ilmenau, Germany.}%
}

% \markboth{Journal of \LaTeX\ Class Files,~Vol.~14, No.~8, December~2026}%


\maketitle

%%%%%%%%%%%%%%%%%%%%%% Text %%%%%%%%%%%%%%%%%%%%
\begin{abstract} %150-250
Affine transformations of three-dimensional volumes, comprising rotations, shears, scalings, and translations, typically require resampling, which introduces interpolation errors and cumulative blurring. We present a method for realizing such transformations with near-perfect accuracy, implemented entirely through Fourier-domain operations. By operating in the Fourier domain, our method inherently achieves ideal sinc interpolation. %, avoiding the smoothing associated with conventional interpolation. 
The key idea is to decompose a general affine transformation into four shears, one scaling, and one translation. Shears and translations are implemented using phase factors based on the Fourier shift theorem, interleaved with one-dimensional fast Fourier transforms, such that the entire transformation requires only one forward and one inverse three-dimensional Fourier transform. For the scaling operation, we propose two strategies. The first involves cropping or expanding the spectrum, achieving high accuracy when the initial array size is appropriately chosen to match the scaling factors. The second employs chirp-z transforms in place of inverse Fourier transforms, enabling arbitrary scaling factors at the expense of being about four times slower. In addition, we introduce an unwrapping method that corrects wrap-around effects after the transformation rather than preventing them through sufficient zero-padding. This makes the computational effort independent of the extent of the transformation and yields speedups of more than two orders of magnitude for strong shears.
\end{abstract}


\section{Introduction}
\IEEEPARstart{A}{ffine} transformations, such as rotation, scaling, shearing and translation, play an important role in processing two- and three-dimensional (2D and 3D) data across various fields, including medicine, biology and geography. Common applications in these fields include the rotation and oblique slice of volumetric data \cite{Zhang_vol}, as well as the registration of multiple datasets, which involves aligning data acquired from different sources or at different times within a common coordinate system \cite{Hill, Sommervold, Darzi, Qu}. Microscopy provides another important field for affine transformation and registration, for example in the multi-view deconvolution of confocal \cite{Heintzmann_ConfMicro} and light-sheet fluorescence microscopy datasets \cite{Preibisch}.
% This registration is also used in microscopy applications, including multi-view deconvolution of confocal \cite{Heintzmann_ConfMicro} and light-sheet microscopy datasets \cite{Preibisch}. 
In these applications, images of the same specimen are acquired from different viewing angles or positions and must be aligned before they can be combined. As described by \cite{Preibisch}, marker-based registration algorithms can identify and establish correspondences between features, such as fluorescent beads acting as fiducial markers in datasets. These correspondences are then used to estimate the parameters of an affine transformation that optimizes the alignment between the datasets. \\
However, once these parameters have been determined, at least one of the datasets must be transformed into the coordinate system of the reference dataset while maintaining its original spatial resolution to the greatest extent possible to match the resolution and sampling of the reference data. This resampling typically involves estimating intensity values from neighboring data points using linear or higher-order interpolation  methods, such as B-spline or Lanczos interpolation \cite{Moraes}. However, a fundamental disadvantage of such interpolation is that it tends to smooth the data in each interpolation step and thus alters the spectrum of the dataset. Repeated resampling during successive affine transformations can compound this effect and lead to substantial blurring. This is particularly detrimental when imaging structures near the spatial resolution limit, such as fine cellular filaments, thin neuronal processes, small blood vessels, or delicate plant root structures. In such cases, blurring can compromise research findings, as reported by Pflugfelder et al. \cite{Pflugfelder} in the tomographic imaging of fine plant roots. \\
In principle, only ideal sinc interpolation can reconstruct a band-limited signal exactly from its samples \cite{Unser}. However, because the sinc kernel has infinite support, direct evaluation is computationally expensive, as each interpolated voxel theoretically depends on all samples in the dataset. To overcome this limitation, sinc interpolation can be implemented more efficiently in the Fourier domain. To this end, we decompose the general three-dimensional affine transformation into four shear operations, one scaling operation, and one translation operation, generalizing the principle of representing three-dimensional rotations as sequences of shears \cite{ChenKaufman}. Each shear and translation can then be implemented by applying a one-dimensional Fourier transform along the corresponding dimension and introducing a simple phase shift, exploiting the Fourier shift theorem \cite{FourierTransforms}. This approach allows us to leverage highly optimized fast Fourier transform (FFT) implementations, such as the Fastest Fourier Transform in the West (FFTW) library \cite{FFTW}. The remaining scaling operation can likewise be performed in the Fourier domain, either by cropping the spectrum according to the Fourier scaling theorem or by employing chirp-$z$ transforms (CZTs). By performing the complete transformation entirely in the Fourier domain, the proposed approach achieves ideal sinc interpolation \cite{Larkin}, preserves the reversibility of the transformation, and enables computationally efficient implementation. \\
We present the mathematical derivation and implementation in detail, enabling near-perfect 3D (and 2D) affine transformations, and propose techniques to accelerate the computation. Our corresponding Julia code is publicly available in our GitHub repository (\url{https://github.com/RainerHeintzmann/AffineTransformsFT.jl}).

\subsection{Related Work}
Fourier-based approaches to geometric image transformation date back to Lawton \cite{Lawton} (1992), who introduced a framework for combining multidimensional Fourier and affine transformations by extending a modified Bluestein chirp algorithm to higher dimensions. Subsequently, Tong and Cox \cite{Tong,Cox} applied those chirp-$z$-based methods to the rotation of two- and three-dimensional nuclear magnetic resonance (NMR) images. By incorporating the rotation parameters directly into the discrete Fourier transform, their method enables high-quality image rotation without conventional spatial-domain interpolation.\\
Li et al. \cite{Li} developed a more general framework for high-quality image and volume resampling, implemented in the frequency domain. Their approach comprises chirp-$z$-based scaling, Fourier shift theorem-based translation, and windowing and padding strategies to reduce resampling artifacts. They applied these techniques to several tasks, particularly scaled rotations. Following the shear-based factorization of rotations described by Unser et al. \cite{Unser}, Li et al. decomposed scaled rotations into three or four scaled shears for 2D and 3D, respectively. They implemented these operations using spectral phase shifts and spectral cropping or zero-padding, thereby performing the required one-dimensional transformations successively in the Fourier domain. Their decomposition of scaled 3D rotations is closely related to our approach to decomposing general 3D affine transformations.\\
Pei and Hsiao \cite{Pei} extended this approach to general spatial affine transformations in 2D by decomposing the linear part of the transformation into three shears and a scaling operation. They also implemented the shear operations using multiplicative phase factors in the Fourier domain (based on the Fourier shift theorem), while performing the scaling operation using the chirp-$z$ transform, which they refer to as the Modified inverse discrete Fourier transform (MIDFT).\\
More recently, Pflugfelder and Scharr \cite{Pflugfelder} (2020) revisited Lawton's approach and developed a mathematical framework for general affine transformations in arbitrary dimensions, based on singular value decomposition (SVD) and chirp-$z$ transforms. They also proposed optimal padding strategies and provided publicly available Python code for the two-dimensional case, demonstrating practically near-lossless results for 2D. Building on Bluestein's original idea of expressing the one-dimensional Fourier transform as a convolution of two signals, Pflugfelder and Scharr extended this approach to higher dimensions. This extension relies on a specific constraint on the affine transformation. Let the transformation of a pixel coordinate $\vec{x} \in \mathbb R^n$ be defined as
\begin{equation*}
    %\mathbf{x}_p = \mathbf{A}\mathbf{p} +\mathbf{x}_0,
    \vec{x}\,' = \mathbf{R}\vec{x} +\mathbf{T},
\end{equation*}
where $\mathbf{R}\in\mathbb{R}^{n\times n}$ is the (linear) transformation matrix and $\mathbf{T}\in\mathbb{R}^n$ is the translation vector (this corresponds to the notation $\mathbf{x}_p = \mathbf{A}\mathbf{p} + \mathbf{x}_0$ in \cite{Pflugfelder}). Assuming unit pixel spacing, $\Delta_{x_i}=1$, and equal data size $N=N_i$ along every dimension $i=1,\dots,n$, the diagonal matrices $\mathbf{D_N}$ and $\mathbf{D}_{\Delta_x}$ introduced in \cite[Eq.~(6)]{Pflugfelder} can be omitted. Under these conditions, the derivation of their dimension-independent convolution formulation requires the existence of a (signed permutation) matrix $\mathbf{P}$, satisfying $\mathbf{P}^{-1}=\mathbf{P}^{\mathsf T}$, such that
\begin{align}\label{equ:Pcondition}
\left(\mathbf{P}^{\mathsf T}\mathbf{R}\right)^{\mathsf T}
=\mathbf{P}^{\mathsf T}\mathbf{R}.
\end{align}
In other words, $\mathbf{P}^{\mathsf T}\mathbf{R}$ must be symmetric. If $\mathbf{R}$ is already symmetric, this condition is satisfied by choosing $\mathbf{P}$ as the identity matrix $\mathbf{P}=\mathbf{I}$. For other matrices, a suitable $\mathbf{P}$ may exist and can, in principle, be identified by testing all possible signed permutation matrices. If no such matrix is found, the authors propose decomposing $\mathbf{R}$ using SVD, writing $\mathbf{R}=\mathbf{U}_2\mathbf{S}\mathbf{U}_1$, where $\mathbf{S}$ is diagonal and $\mathbf{U}_1$ and $\mathbf{U}_2$ are assumed to be symmetric for real-valued $\mathbf{R}$. This decomposition allows the transformation procedure to be split into three successive transforms corresponding to $\mathbf{U_1}$, $\mathbf S$, and $\mathbf{U_2}$, each satisfying \eqref{equ:Pcondition} with $\mathbf P =\mathbf I$. However, this symmetry assumption of $\mathbf{U_1}$ and $\mathbf{U_2}$ does not hold in general for dimensions $n>2$. Supplementary Material, Section A, presents a counterexample based on the SVD of a randomly generated $3 \times 3$ matrix, for which the resulting matrices are neither symmetric nor satisfy \eqref{equ:Pcondition}. The accompanying code for testing the existence of a suitable signed permutation matrix $\mathbf{P}$ for a random matrix is available in our GitHub repository. \\
Since the SVD-based approach of \cite{Pflugfelder} does not generalize to $n>2$, and, to the best of our knowledge, no other Fourier-based method handles general affine transformations in 3D, we revisit the approach of Li et al.~\cite{Li} and extend it to arbitrary 3D affine transformations.

\subsection{Our Contribution}
The main contributions of this work can be summarized as follows:
\begin{itemize}
    \item We propose a decomposition of general three-dimensional affine transformations into six elementary operations: four shears, one scaling and one translation operation. 

    \item We present and compare two implementation approaches: a chirp-$z$ transform-based method, offering greater flexibility, and a Fourier-scaling-based method, offering higher computational speed.
    
    \item We introduce a novel \textit{unwrapping} procedure that eliminates the need for padding and makes the computational cost independent of the extent of the affine transformation. %, depending solely on the size of the initial volume.

    \item We developed efficient implementations of both methods (chirp-$z$-based and Fourier-scaling-based) in Julia \cite{Julia} and made the accompanying code publicly available in our GitHub repository (\url{https://github.com/RainerHeintzmann/AffineTransformsFT.jl}).
\end{itemize}

\section{Theoretical Background}
This section briefly summarizes the mathematical concepts underlying the proposed transformation framework, including affine transformations, Fourier-domain shifting and scaling, and chirp-$z$ transforms.

\subsection{3D Affine Transformations}
An affine transformation of a vector $\vec{x} \in \mathbb{R}^n$ consists of a linear transformation, represented by a matrix $\mathbf{R} \in \mathbb{R}^{n \times n}$, followed by a translation, represented by a vector $\mathbf{T} \in \mathbb{R}^n$. The resulting transformation
\begin{equation*}
    \vec{x}\,' = \mathbf{R}\vec{x} + \mathbf{T}
\end{equation*}
can, however, equivalently be expressed using homogeneous coordinates. In three dimensions, a spatial point $\vec x=(x,y,z)$ is extended to $(x,y,z,1)$, allowing translation and linear transformation to be represented by a single matrix: % matrix-vector product
\begin{equation*}\label{equ:AffineTransformation}
    \begin{pmatrix}
        x' \\
        y' \\
        z' \\
        1 
    \end{pmatrix}
    = 
    \begin{pmatrix}
        r_{11} & r_{12} & r_{13} & t_x \\
        r_{21} & r_{22} & r_{23} & t_y \\
        r_{31} & r_{32} & r_{33} & t_z \\
        0 & 0 & 0 & 1 \\
    \end{pmatrix}
    \begin{pmatrix}
        x \\
        y \\
        z \\
        1 
    \end{pmatrix}
        = 
    \begin{pmatrix}
        \mathbf R & \mathbf T \\
        \mathbf 0 & 1
    \end{pmatrix}
    \begin{pmatrix}
        \vec x \\
        1 
    \end{pmatrix}.
\end{equation*}
%where $\mathbf R \in \mathbb R^{3 \times 3}$ represents the linear component of the transformation and $\mathbf T = (t_x,t_y,t_z)^T \in \mathbb R^3$ represents the translation. 
Applying this affine transformation to the coordinates of a 3D volume defines new spatial locations for the data points, which may no longer coincide with the regular grid used for data storage and visualization. Therefore, an interpolation method is required to obtain the transformed volume. In the approach presented here, this resampling is performed in the Fourier domain rather than through conventional spatial-domain interpolation.

\subsection{Fourier Shift Theorem}
The Fourier shift theorem \cite{FourierTransforms} provides the theoretical foundation for our framework. % The Fourier shift theorem provides the basis for the subsequent derivations / for our method. 
It states that a shift in the spatial domain corresponds to a multiplication of the Fourier transform by a specific phase factor. In detail, if a function $f(x)$ for $x \in \mathbb R$ is shifted by a displacement $t\in \mathbb R$, such that
\begin{equation*}
f'(x) = f(x-t),
\end{equation*}
then its Fourier transform is given by 
\begin{equation*}
\mathcal{F}\{f'\} (\xi)
= e^{-2\pi i \xi t }
\mathcal{F}\{f\}(\xi),
\end{equation*}
where $i$ denotes the imaginary unit, $\xi$ denotes the frequency and $\mathcal{F}\{\cdot\}$ the Fourier transform. %Thus, a general spatial translation can be represented as simple phase modulation in the Fourier domain.

\subsection{Fourier Scaling Theorem}
In addition to translation, a scaling operation in the spatial domain can also be represented in the Fourier domain. If the spatial coordinates of the one-dimensional function $f(x)$ are scaled by a factor $s \neq 0$, such that
\begin{equation*}
f'(x) = f(sx),
\end{equation*}
then its Fourier transform is given by %\cite{FourierTransforms}
\begin{equation} \label{eq:ScalingTheorem}
\mathcal{F}\{f'\}(\xi) = \frac{1}{\lvert s\rvert}
\mathcal{F}\{f\}\left(\frac{\xi}{s}\right).
\end{equation}
Thus, the Fourier transform of the scaled function is obtained by evaluating the Fourier transform of the initial function at the rescaled frequency coordinate $\xi/s$ and multiplying the result by the amplitude factor $1/\lvert s\rvert$. The same property also extends to reflections of the function, which correspond to the special case $s=-1$. In this case, $f'(x)=f(-x)$, and the Fourier transform therefore satisfies
\begin{equation} \label{equ:reflectionFT}
\mathcal{F}\{f'\}(\xi)=\mathcal{F}\{f\}(-\xi).
\end{equation}
A reflection in the spatial domain corresponds to a reflection of the spectrum in the Fourier domain.

\subsection{Chirp-$z$ Transform}
The Fourier scaling theorem shows that spatial scaling corresponds to an inverse scaling of the frequency coordinates. Consequently, the desired frequency samples after scaling may not coincide with the standard frequency grid of the discrete Fourier transform (DFT). However, the chirp-$z$ transform, also referred to as Bluestein's chirp algorithm \cite{Bluestein}, provides an efficient method for evaluating the $z$-transform, which generalizes the Fourier transform, making it well suited for implementing scaling factors that cannot be represented exactly by the discrete Fourier grid. In its discrete form, the $z$-transform can be expressed as
\begin{equation} \label{equ:zTransform}
X_k = \sum_{n=0}^{N-1} x_n z^{kn},
\qquad k=0,\dots,K-1,
\end{equation}
where $z$ denotes an arbitrary complex number and $x_n$ the $n$-th given data point. In contrast to the DFT, for which the evaluation points are restricted to uniformly spaced points on the unit circle,
\begin{equation*}
z_{\text{DFT}} = e^{-2\pi i /N},
\end{equation*}
the CZT provides greater flexibility in selecting the evaluation points by varying the corresponding $z$ and, consequently, the trajectory in the complex plane. For efficient evaluation, the identity 
\begin{equation*}
    2nk = k^2 + n^2 -(k-n)^2
\end{equation*}
is inserted in \eqref{equ:zTransform} to obtain
\begin{equation}
    X_k =\sum_{n=0}^{N-1} x_nz^{nk} = z^{\frac{k^2}{2}}  \sum_{n=0}^{N-1} x_n z^{\frac{n^2}{2}} z^{-\frac{(k-n)^2}{2}}.
\end{equation}
As this sum represents the discrete convolution of the two signals $a=(a_n)_{n}$ and $b=(b_m)_{m}$, for ${n=0,\dots,N-1}$, and ${m=-N+1, \dots, K-1}$, with
\begin{align}
\begin{split}\label{equ:Sequences}
    a_n &= x_n z^{\frac{n^2}{2}},\\
    b_{k-n} &= z^{-\frac{(k-n)^2}{2}},
\end{split}
\end{align}
the $z$-transform can be efficiently computed for any $z \in \mathbb C$ via fast Fourier transforms using the convolution theorem \cite{FourierTransforms}
\begin{equation*}
    a * b = \mathcal F^{-1}\{\mathcal F\{a\}\cdot \mathcal F\{b\}\},
\end{equation*}
where $*$ denotes the convolution operator.

\section{Proposed Method}
Exploiting the Fourier properties introduced in the previous section, we present our method and its implementation details in this section. We first describe the specific matrix decomposition and then explain how the individual operations are implemented, including the shears, translation, and two alternative approaches to scaling. Finally, we address initial permutations and the two approaches for handling wrap-around effects: pre-zero-padding and the proposed accelerated unwrapping procedure.

\subsection{Matrix Decomposition}
\begin{figure*}[t]
    \centering
    \includegraphics[width=\textwidth]{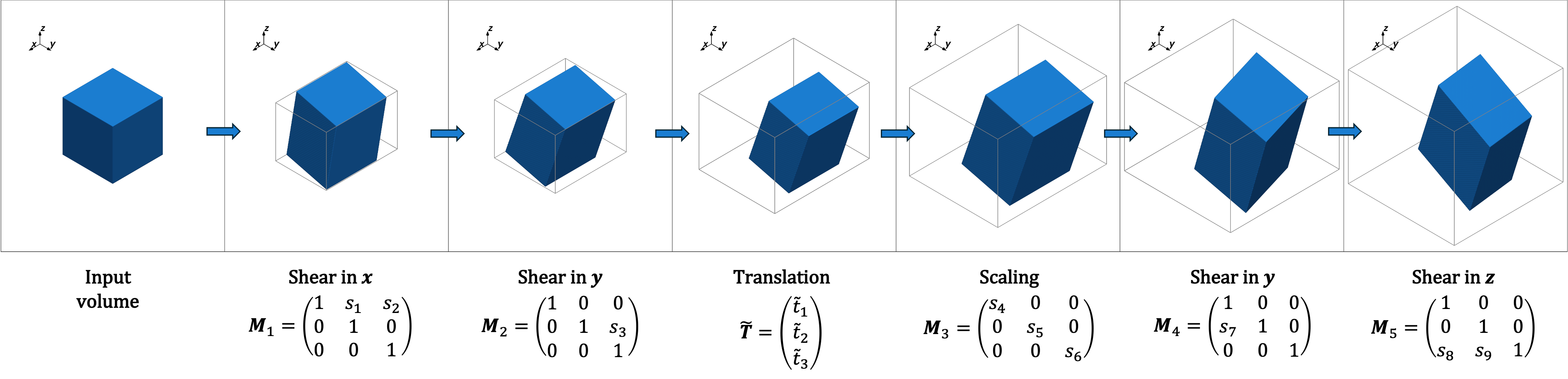}
    \caption{Decomposition of an affine transformation into elementary steps, illustrated on a homogeneous cube of $128 \times 128 \times 128$ voxels. From left to right, the input volume is successively sheared in $x$ ($\mathbf{M}_1$) and $y$ ($\mathbf{M}_2$), translated ($\tilde{\mathbf{T}}$), scaled ($\mathbf{M}_3$), and sheared in $y$ ($\mathbf{M}_4$) and $z$ ($\mathbf{M}_5$). The gray wireframes outline the extent of the output at each step, and the coordinate origin $(0,0,0)$ lies at its center. The shear and scaling matrices follow directly from our matrix decomposition \eqref{equ:Msequence}. For efficiency, the translation is applied before the scaling, so the original translation $\mathbf{T}$ must first be adjusted to $\tilde{\mathbf{T}}$. In this example, $\vec{s} = (s_1, \dots, s_9) = (0.2, -0.2, 0.2, 1.2, 1.2, 1.2, 0.3, 0.3, -0.3)$ and $\mathbf{T} = (-30, 20, -20)^T$.}
    \label{fig:trafo_steps}
\end{figure*}    
The central idea of our approach is to decompose the general 3D affine transformation into a sequence of elementary transformations consisting only of shears, scalings, and translations. Our decomposition is such that each step can be performed efficiently by a multiplication in a corresponding space representing a mixture of real-space and Fourier-space axes. We use the Fourier shift and scaling theorems to realize the shears, translation and scalings, thereby avoiding explicit interpolation of the data points in the spatial domain. \\ %As a result, the transformation can be performed directly in the Fourier domain, which reduces interpolation-related errors and improves the accuracy of the overall transformation. \\

\noindent Let $\mathbf{R}$ denote the $3\times3$ matrix representing the linear component of the affine transformation,
\begin{equation*}
\mathbf{R} =
\begin{pmatrix}
r_{11} & r_{12} & r_{13} \\
r_{21} & r_{22} & r_{23}\\
r_{31} & r_{32} & r_{33} 
\end{pmatrix}.
\end{equation*}
We factorize $\mathbf{R}$ into a product of five elementary transformation matrices,
\begin{equation} \label{equ:Msequence}
\mathbf{R}
= \mathbf{M}_5
\mathbf{M}_4
\mathbf{M}_3
\mathbf{M}_2
\mathbf{M}_1,
\end{equation}
where each matrix represents either a shear or a scaling operation. Specifically, 
\begin{alignat*}{2}
    &\mathbf M_1 = 
    \begin{pmatrix}
        1 & s_1 & s_2 \\
        0 & 1 & 0 \\
        0 & 0 & 1 \\
    \end{pmatrix}, \quad
    &&\mathbf M_4 = 
    \begin{pmatrix}
        1 & 0 & 0 \\
        s_7 & 1 & 0 \\
        0 & 0 & 1 \\
    \end{pmatrix},\\
    & \mathbf M_2 = 
    \begin{pmatrix}
        1 & 0 & 0 \\
        0 & 1 & s_3 \\
        0 & 0 & 1 \\
    \end{pmatrix}, \quad
    && \mathbf M_5
    = \begin{pmatrix}
        1 & 0 & 0 \\
        0 & 1 & 0 \\
        s_8 & s_9 & 1 \\
    \end{pmatrix},\\
    &\mathbf M_3 = 
    \begin{pmatrix}
        s_4 & 0 & 0 \\
        0 & s_5 & 0 \\
        0 & 0 & s_6\\
    \end{pmatrix}. 
\end{alignat*}
The four matrices $\mathbf{M}_1$, $\mathbf{M}_2$, $\mathbf{M}_4$, and $\mathbf{M}_5$ each represent a shear transformation along a single coordinate axis, while $\mathbf{M}_3$ represents a scaling along all three coordinate axes. The new parameters $s_i, ~i=1,\dots,9,$ are derived from the entries of $\mathbf R$ as follows:
\begin{alignat*}{2}
    &  s_4= r_{11}, \qquad 
    && s_3 = \frac{r_{23} r_{11} - r_{13}r_{21}}{r_{22}r_{11}-r_{12}r_{21}}, \qquad \\
    & s_1 = \frac{r_{12}}{r_{11}}, \qquad 
    && s_5= r_{22} - \frac{r_{12}r_{21}}{r_{11}}, \qquad \\
    & s_2 = \frac{r_{13}}{r_{11}}, \qquad 
    && s_9= \frac{r_{32}r_{11} - r_{12}r_{31}}{r_{22}r_{11} - r_{12}r_{21}},\\
    & s_7= \frac{r_{21}}{r_{11}}, \qquad 
    && s_8= \frac{r_{31}}{r_{11}} - \frac{r_{21}}{r_{11}} s_9, \\
    \mathrlap{s_6=r_{33} - \left(r_{23} - \frac{r_{13}r_{21}}{r_{11}}\right)s_9 - \frac{r_{13}r_{31}}{r_{11}}.}
\end{alignat*}
The scaling coefficients $s_4, \; s_5$ and $s_6$ must be non-zero to ensure that the transformation is non-singular. Thus, the linear transformation reduces entirely to elementary operations with known Fourier-domain counterparts. \autoref{fig:trafo_steps} provides a visualization of the resulting sequence of partial transformations, including the translation.

\subsection{Implementation}
\begin{figure*}[!t]
\centering
\includegraphics[width=\textwidth]{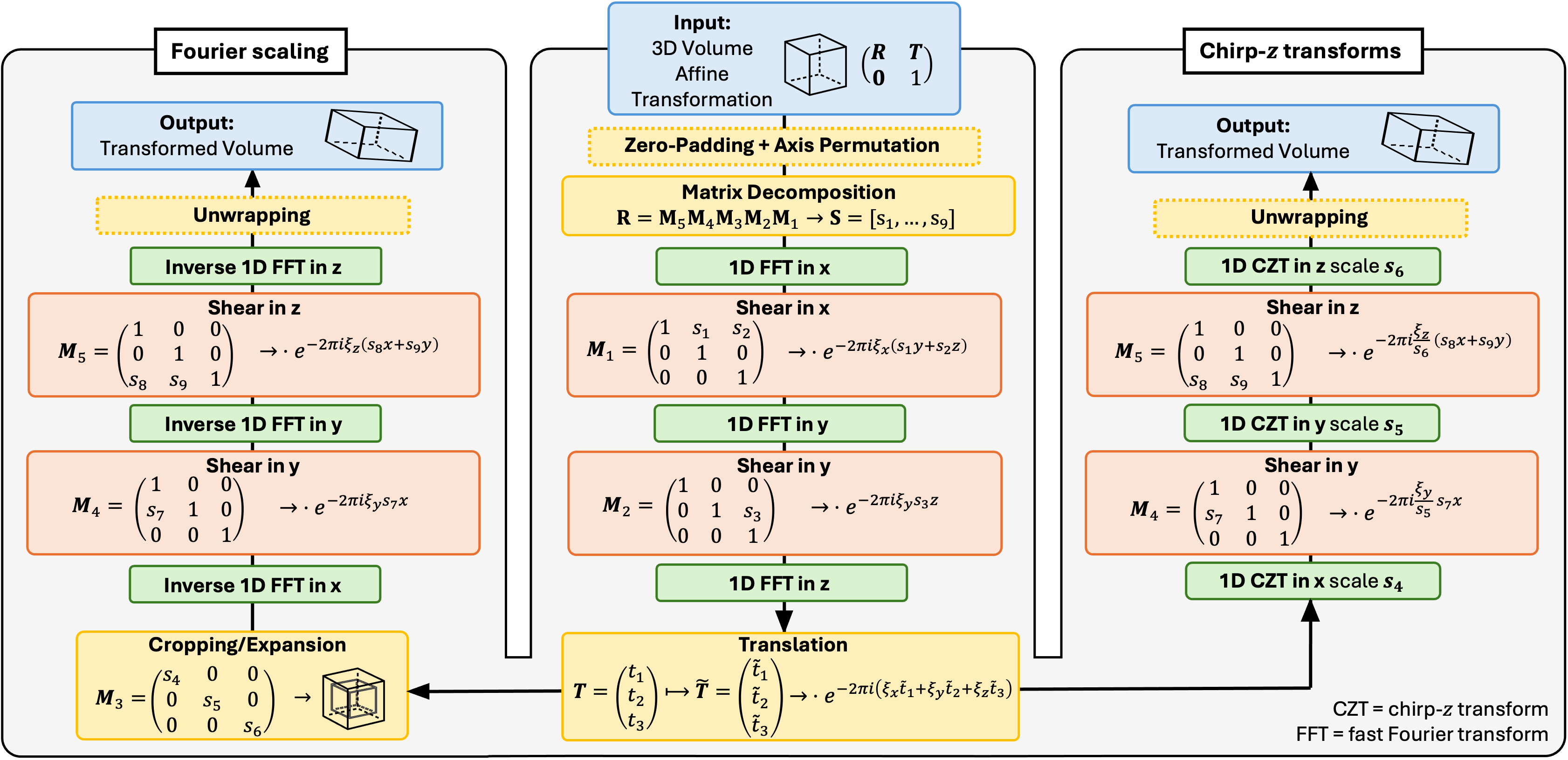}
\caption{Flowchart of the proposed Fourier-based affine transformation. The input volume may be zero-padded and axis-permuted. The linear part $\mathbf{R}$ of the affine transformation is then decomposed as $\mathbf{R} = \mathbf{M}_5\mathbf{M}_4\mathbf{M}_3\mathbf{M}_2\mathbf{M}_1$, which yields the parameters $\vec{s} = (s_1, \dots, s_9)$. In the forward pass (center), 1D FFTs along $x$, $y$ and $z$ are interleaved with the shears $\mathbf{M}_1$ and $\mathbf{M}_2$. Each shear is applied as a multiplication with a phase factor along the axis that has just been transformed. The adjusted translation $\tilde{\mathbf{T}}$ is applied as a phase ramp in the full 3D Fourier domain. The scaling $\mathbf{M}_3$ and the remaining shears $\mathbf{M}_4$ and $\mathbf{M}_5$ are applied during the backward pass, using one of two variants. Using Fourier scaling (left), the volume is scaled by cropping or expanding the Fourier spectrum, followed by inverse 1D FFTs interleaved with the remaining shears. In the chirp-$z$ variant (right), the inverse transforms are replaced by 1D chirp-$z$ transforms (CZTs) with scales $s_4$, $s_5$ and $s_6$. These combine the scaling and the inverse transform in a single step, which requires the shear phase factors to be rescaled accordingly. In both variants, the result is finally unwrapped to obtain the transformed volume if no zero-padding was applied.}
\label{fig:Flowchart}
\end{figure*}

%The complete transformation is implemented as a sequence of operations based on the decomposition of the linear transformation matrix. 
\autoref{fig:Flowchart} provides an overview of the complete transformation procedure. Starting from the input 3D volume and the specified affine transformation, we first determine whether initial padding is required to avoid wrap-around artifacts, which arise from the periodicity assumed by Fourier transforms. Alternatively, these artifacts can be handled in a post-processing step using our novel unwrapping procedure described below. We then compute the nine parameters $s_i$ obtained from the matrix decomposition, which determine the five successive operations to be performed. The implementation of these operations follows the same principle as a three-dimensional Fourier-based spatial shift. Such a shift consists of a three-dimensional forward FFT, multiplication by the corresponding phase factor to perform the shift, and a subsequent three-dimensional inverse FFT. Since higher-dimensional FFTs are computed through successive one-dimensional FFTs, the intermediate results obtained after each one-dimensional transform can be exploited to implement the individual shear operations without requiring any additional Fourier transformation. Specifically, each shear is represented by a location- and spatial-frequency-dependent phase modification in the Fourier domain and applied after the corresponding one-dimensional Fourier transform. The scaling transformation represented by $\mathbf{M}_3$ is implemented using one of the two approaches. The first provides a close fractional approximation of the desired scale by cropping or zero-padding the data in Fourier space. The second achieves a more accurate scaling through the use of specific chirp-$z$ transforms. The translation defined by $\mathbf{T}$ is mathematically applied after the linear transformation $\mathbf{R}$. However, to reduce the number of required Fourier transforms and thereby improve computational efficiency, we incorporate the translation between the second shear $\mathbf{M}_2$ and the scaling operation $\mathbf{M}_3$, where the data are already available in the full three-dimensional Fourier domain. Since the translation is then applied at a different stage of the transformation sequence, the translation vector must be pre-compensated to ensure that the desired final shift $\mathbf{T}$ is obtained after all subsequent operations.

\subsection{Shears}
To apply the individual shearing transformations in the Fourier domain, each spatial-domain shear is expressed as a corresponding phase factor in Fourier space, exploiting the Fourier shift theorem. Since the displacement introduced by one shear depends linearly on one or more of the other spatial coordinates, the resulting phase factor likewise depends on the same coordinates. Hence, the $x$-coordinate transformation given by $\mathbf M_1$, defined by
\begin{equation*}
x' = x + s_1 y + s_2 z, 
\end{equation*}
is implemented by first applying a one-dimensional Fourier transform along the $x$-axis, and multiplying the resulting Fourier coefficients by the phase term depending linearly on the $y$- and $z$-position
\begin{equation*}
\gamma_1(\xi_x,y,z) = e^{-2\pi i \xi_x(s_1 y+s_2 z)},
\end{equation*}
where $\xi_x$ denotes the frequency along the $x$-axis. The same procedure is subsequently applied to the second shear, $\mathbf M_2$, by performing another one-dimensional Fourier transform along the $y$-axis followed by multiplying by the $z$-dependent phase factor
\begin{equation*}
\gamma_2(\xi_x,\xi_y,z) = e^{-2\pi i \xi_y s_3 z},
\end{equation*}
as this shear introduces a spatial shift in $y$ according to $y' = y + s_3 z$. Then, after performing an FFT along the $z$-axis, the translation ($\mathbf T$) and scaling ($\mathbf M_3$) are implemented in the full three-dimensional Fourier domain as described in the following subsections. The remaining shears, represented by $\mathbf M_4$ and $\mathbf M_5$, are implemented analogously. Starting from the Fourier representation of the partially transformed volume data, a one-dimensional inverse Fourier transform is first applied along the $x$-axis, not reversing the order of transform directions of the forward transform. The $x$-dependent shear in $y$-direction defined by $\mathbf M_4$ is then implemented by multiplying the resulting coefficients by 
\begin{equation*}
    \gamma_4(x,\xi_y,\xi_z) = e^{-2\pi i \xi_y s_7 x}.
\end{equation*}
Next, a further inverse Fourier transform is applied along the $y$-axis, followed by multiplication by
\begin{equation*}
    \gamma_5(x,y,\xi_z) = e^{-2\pi i \xi_z(s_8x+s_9y)}
\end{equation*}
to perform the last shear $\mathbf M_5$. Finally, the remaining inverse Fourier transform is applied along the $z$-axis to fully return to the spatial domain.

\subsection{Translation}
The translation operation defined by $\mathbf T = (t_1,t_2,t_3)^T$ can likewise be represented by a location-independent phase factor in the Fourier domain. Since the translation acts along all three spatial axes, the corresponding phase factor must be applied to the full three-dimensional Fourier transform. As this 3D Fourier transform is already computed as part of the shearing process, the translation can be incorporated directly into this step, saving additional Fourier transforms. However, since the application of the translation is followed by further scale and shear operations, the translation vector must first be pre-compensated to account for them. Mathematically, the effects of the subsequent transformations $\mathbf M_3$ to $\mathbf M_5$ must be compensated for. If $\vec{x}\,' = \mathbf M_2 \mathbf M_1 \vec x$ denotes the coordinate vector after the first two shear transformations, the pre-compensated translation vector $\tilde{\mathbf{T}}$ is first added to $\vec{x}\,',$ after which the remaining three transformations are applied. Thus, the adjusted vector $\tilde{\mathbf T} = (\tilde t_1, \tilde t_2, \tilde t_3)^T$ must satisfy
\begin{equation*}
\mathbf M_5 \mathbf M_4 \mathbf M_3
(\vec x' + \tilde{\mathbf T}) = \mathbf M_5 \mathbf M_4 \mathbf M_3 \vec{x}\,' + \mathbf T.
\end{equation*}
It follows, that the new translation is given by
\begin{equation*}
\tilde{\mathbf T} = \mathbf M_3^{-1} \mathbf M_4^{-1} \mathbf M_5^{-1} \mathbf T.
\end{equation*}
The specific coefficients are computed via:
\begin{align*}
    \tilde t_1 &= \frac{t_1}{s_4}, \\
    \tilde t_2 &= \frac{t_2-s_7 t_1}{s_5}, \\
    \tilde t_3 &= \frac{t_3 - s_8 t_1 - s_9 t_2}{s_6}. 
\end{align*}
After all three forward FFTs have been performed, the resulting Fourier coefficients are subsequently multiplied by the phase factor corresponding to the pre-compensated translation:
\begin{equation*}
    \gamma_{\tilde{\mathbf T}}(\xi_x,\xi_y,\xi_z)
    = e^{-2\pi i \boldsymbol{\xi}^T \tilde{\mathbf T}}
    = e^{-2\pi i \left(\xi_x \tilde t_1 + \xi_y \tilde t_2 + \xi_z \tilde t_3 \right)}.
\end{equation*}

\subsection{Scaling}
The scaling in all three spatial dimensions is defined by the matrix $\mathbf M_3$,
\begin{equation} \label{equ:M3}
    \mathbf M_3(x,y,z)^T=(s_4 x, \; s_5 y, \; s_6 z)^T,
\end{equation}
and can likewise be implemented directly in the Fourier domain, using either cropping/padding in Fourier-space, or chirp-$z$ transforms on the return path to real space. A scaling factor $s_i>1$ corresponds to a zoom-in of the volume, whereas a scaling factor $0<s_i<1$ corresponds to a zoom-out.\\

\subsubsection{Scaling with the Fourier Scaling Theorem}
As introduced earlier, the Fourier scaling theorem describes how scaling the argument of a function by a factor $s$ corresponds to an inverse scaling of its frequencies. Specifically, the Fourier transform of the coordinate-scaled function at frequency $\xi$ can be obtained by evaluating the Fourier transform of the unscaled function at $\xi/s$ and multiplying the result by $1/\lvert s\rvert$, as given in \eqref{eq:ScalingTheorem}. Since the (inverse) DFT is defined on a fixed discrete frequency grid, the Fourier-domain data must therefore be adjusted to account for the desired scaling before transforming back to the spatial domain.\\
The requested pixel coordinate mappings $x \mapsto s_4x$, $y \mapsto s_5y$, and $z \mapsto s_6z$, defined by $\mathbf M_3$, result in the argument transformation $f(x/s_4,\,y/s_5,\,z/s_6)$ of our 3D volume $f$. A scaling factor $s_i, \; i\in \{4,5,6\},$ satisfying $0<s_i<1$, results in a compression of the required frequency range, as follows from the Fourier scaling theorem with inverse scaling 
\begin{align*}
    \mathcal F \{ f(x/s_i) \} (\xi) = \vert s_i \vert \mathcal{F}\{f(x)\}(s_i \xi).
\end{align*}
Since the scaled spectrum is obtained by evaluating the original spectrum at $s_i\xi$, scaling with $0<s_i<1$ requires restricting the original spectrum to the frequency range $|\xi|\leq s_i\xi_{\max}$, where $\xi_{\max}$ denotes the Nyquist frequency.
%\textit{Consequently, the spectrum of the scaled volume at frequency $\xi$ is given by the original spectrum at $s_i \xi$. Therefore, only original frequencies with $\lvert \xi \rvert \leq s_i \xi_{\max}$ are needed, where $\xi_{\max}$ corresponds to the Nyquist frequency of the original spectrum.} 
The spectrum is therefore cropped to this range, and the components above $s_i \xi_{\max}$, which would be mapped beyond the maximum representable frequency, are discarded. These discarded components cannot be recovered after the transformation, rendering this part of the affine transformation irreversible. Conversely, for $s_i>1$, the required frequency range increases accordingly. The frequency-domain representation must therefore be extended through zero-padding to cover the frequency range up to $s_i \xi_{\max}$ to accommodate the additional frequency range. For negative scaling factors, the magnitude $\lvert s_i\rvert$ determines the change in frequency support, while the negative sign introduces a reflection of the corresponding frequency axis (see \eqref{equ:reflectionFT}). Thus, the overall frequency-domain transformation involves cropping or zero-padding according to $\vert s_i\vert$, along with a reversal of the frequency axis, if necessary, while preserving the Fourier center. \\
Because the DFT is defined on a discrete frequency grid, the desired boundary $\vert s_i \vert \xi_{\max}$ will generally not coincide with an integer-valued frequency index. The corresponding frequency-domain limits must therefore be rounded to the nearest admissible integer size. This discretization introduces a deviation from the intended scaling factor, which is usually small for large sized dimensions of the array but can be large for small array size dimensions. 
One solution is to pad the volume with zeros at the outset so that the dimensions, when multiplied by the scaling factors, result in approximately an integer. After modifying the Fourier-domain support in all three dimensions, the result must be multiplied by $\lvert s_4s_5s_6\rvert$.\\
% reinterpreted frequencies

\subsubsection{Scaling with the Chirp-$z$ Transform}
During scaling using the described cropping/padding strategy in Fourier space, inaccuracies arise from the need to choose a discrete cropped size. These sources of error can be avoided by incorporating the scaling directly into the inverse Fourier transform, as follows. \\ 
The continuous inverse one-dimensional Fourier transform of a function $f$ with Fourier transform $\hat{f}=\mathcal{F}\{f\}$ is defined as
\begin{align} 
\label{equ:InverseScaledFT}
f(x) = \int_{-\infty}^{\infty} \hat{f}(\xi) e^{i2\pi \xi x}\,d\xi.
\end{align}
Therefore, the function $f'(x)=f(sx)$ with scaling factor $s$ can be obtained by
\begin{align*} 
f'(x) = f(sx)
= \int_{-\infty}^{\infty} \hat{f}(\xi)e^{i2\pi \xi s x}\,d\xi,
\end{align*}
which follows directly by substituting $sx$ for $x$ in \eqref{equ:InverseScaledFT}. Thus, the scaling can be incorporated within the kernel of the inverse Fourier transform, while the initial Fourier transform $\hat{f}$ remains unchanged. The corresponding discrete formulation with $N$ samples is
\begin{align*}
    x_k' = \sum_{n=0}^{N-1} \hat x_n e^{i2\pi s k n /N}, \qquad k=0,\dots,K-1,
\end{align*}
where $x_k'$ denotes the discretized value of $f'$ at the $k$-th sampling point, and $\hat{x}_n$ denotes the $n$-th Fourier coefficient of the DFT of $f$. This transform is generally no longer a standard DFT, as the exponent does not correspond to integer multiples of the fundamental Fourier frequency. However, it can be expressed in terms of the $z$-transform by defining the parameter $z$ as
\begin{align*}
z = e^{i2\pi s/N},
\end{align*}
and evaluating 
\begin{equation*}
x_k' = \sum_{n=0}^{N-1} \hat x_n z^{kn}
\end{equation*}
according to \eqref{equ:zTransform}. As mentioned, Bluestein's method \cite{Bluestein} evaluates this transform efficiently by expressing it as a convolution of the two sequences 
\begin{align*}
    a_n &= \hat x_n z^{\frac{n^2}{2}} = \hat x_n e^{i\pi s n^2 /N},\\
    \text{and} \quad b_{m} &= z^{-\frac{m^2}{2}}=e^{-i\pi s m^2 /N}
\end{align*}
(cf. \eqref{equ:Sequences}), which can be computed using FFTs exploiting the convolution theorem. This yields the desired scaled spatial-domain signal without explicitly cropping or zero-padding the Fourier-domain representation. \\

\noindent However, unlike the explicit cropping of the Fourier spectrum described in the previous subsection, the chirp-$z$ transform does not inherently discard frequency components that exceed the Nyquist limit of the output sampling grid. For scaling factors $0<\vert s \vert<1$, these components can therefore lead to aliasing in the resulting spatial-domain signal, as they are mapped onto frequencies within the representable range of the output grid. To avoid these aliasing artefacts, the Fourier spectrum should be low-pass filtered before applying the chirp-$z$ transform by setting all coefficients outside the centred frequency region bounded by $\vert s \vert \xi_{\max}$ to zero. \\
%This corresponds to the same frequency-domain cropping operation described in the previous subsection, but without requiring the cropped spectrum to be resampled onto a discrete grid of a particular size. Consequently, the chirp-$z$-transform retains its advantage of avoiding inaccuracies caused by discrete cropping boundaries while still preventing aliasing due to frequencies beyond the output Nyquist limit.

\subsubsection{Preserving the Intensity}
Of all the operations in the transformation sequence, only the scaling changes the volume of the transformed object. In general, the absolute value of the determinant of a linear transformation gives the factor by which it changes volumes. Each shear matrix $\mathbf M_1$, $\mathbf M_2$, $\mathbf M_4$, and $\mathbf M_5$ is triangular with unit diagonal, so its determinant is one. Because $\det(\mathbf A\mathbf B) = \det(\mathbf A)\det(\mathbf B)$, the decomposition \eqref{equ:Msequence} gives
\begin{equation} \label{equ:detR}
    \det(\mathbf R) = \det(\mathbf M_3) = s_4\, s_5\, s_6 .
\end{equation}
A resampling that keeps the voxel values of the input preserves the local intensity, but the total intensity $\int I\,\mathrm{d}V$ grows by the factor $\vert s_4 s_5 s_6\vert$, since every volume element is stretched by this factor. In many applications this is the desired behavior. If the voxel values are instead a density whose integral must be conserved, such as a photon count, mass, or probability, the transformed volume must additionally be divided by $\vert\det(\mathbf R)\vert = \vert s_4 s_5 s_6 \vert$. Our implementation supports both variants: by default the local intensity is preserved, and optionally the result is normalized by $\vert s_4 s_5 s_6 \vert$ so that the total intensity is conserved.\\

\subsection{Initial Permutations}
The order in which the three spatial axes are arranged affects the resulting decomposition of $\mathbf R$ and, in particular, the scaling factors in $\mathbf{M}_3$. Since these scaling factors determine the extent to which high frequencies are cropped during the scaling transformation, different axis permutations can result in different amounts of frequency information being retained. To minimize information loss, all six possible permutations $[x,y,z], [x,z,y], [y,x,z],[y,z,x], [z,x,y], [z,y,x]$ are evaluated beforehand, and the permutation yielding the greatest amount of retained frequency information is selected. For each permutation, $\mathbf{R}$ is first computed, from which the corresponding scaling factors $s_4, \, s_5,$ and $s_6$ are obtained. The amount of retained frequency information is then quantified by
\begin{align*}
\mathrm{info} = \prod_{i=4}^{6} \min\left\{\lvert s_i\rvert,1\right\}.
\end{align*}
This measure accounts for the frequency loss caused by scaling factors with $\lvert s_i\rvert<1$, which requires cropping of the high-frequency components, while scaling factors with $\lvert s_i\rvert\geq1$ do not contribute to frequency-domain cropping. %The permutation with the largest value of $\mathrm{info}$ is selected, thereby minimizing the overall frequency-domain cropping and, consequently, the loss of frequency information during the subsequent scaling process.

\subsection{Handling Wrap-Arounds}
During the affine transformation process, parts of the volume may extend beyond the boundaries of the initial computational domain. Because of the periodicity inherent to the discrete Fourier transform, data extending beyond these boundaries can wrap around to the opposite side of the 3D array, resulting in undesired overlap and loss of spatial correspondence. To preserve the original information and maintain the reversibility of the transformation, these effects should be avoided.\\ 

\subsubsection{Initial Zero-Padding}
The straightforward approach to preventing wrap-around effects is to enlarge the computational domain before applying the transformation by zero-padding the input volume. This provides additional space to accommodate the transformed volume and helps prevent data from wrapping around the array boundaries. The required padding extent is determined by tracking the eight corner-vertices of the input volume through the sequence of transformation matrices $\mathbf{M}_i$, $i=1,\!\ldots\!,5$, and the translation $\tilde{\mathbf{T}}$. For each spatial dimension, the maximum transformed vertex coordinate across all intermediate transformations is used to determine the bounding box of the transformed volume and, consequently, the required padded dimensions. \\

\noindent Although this approach helps to retain the complete transformed volume, it can substantially increase the initial size of the three dimensional array, thereby increasing both memory requirements and computational effort. In particular, since the computational cost of FFTs scales as $\mathcal{O}(N\log N)$, where $N$ denotes the total number of array elements, enlarging the computational domain increases the overall computational cost accordingly. This becomes particularly disadvantageous for transformations involving large spatial displacements, as these require more extensive zero-padding and consequently larger arrays, without adding any new information to the data.\\ %Therefore, initial zero-padding is implemented as an optional feature rather than being enabled by default.\\

\subsubsection{Unwrapping}
\begin{figure}
    \centering
    \includegraphics[width=0.96\linewidth]{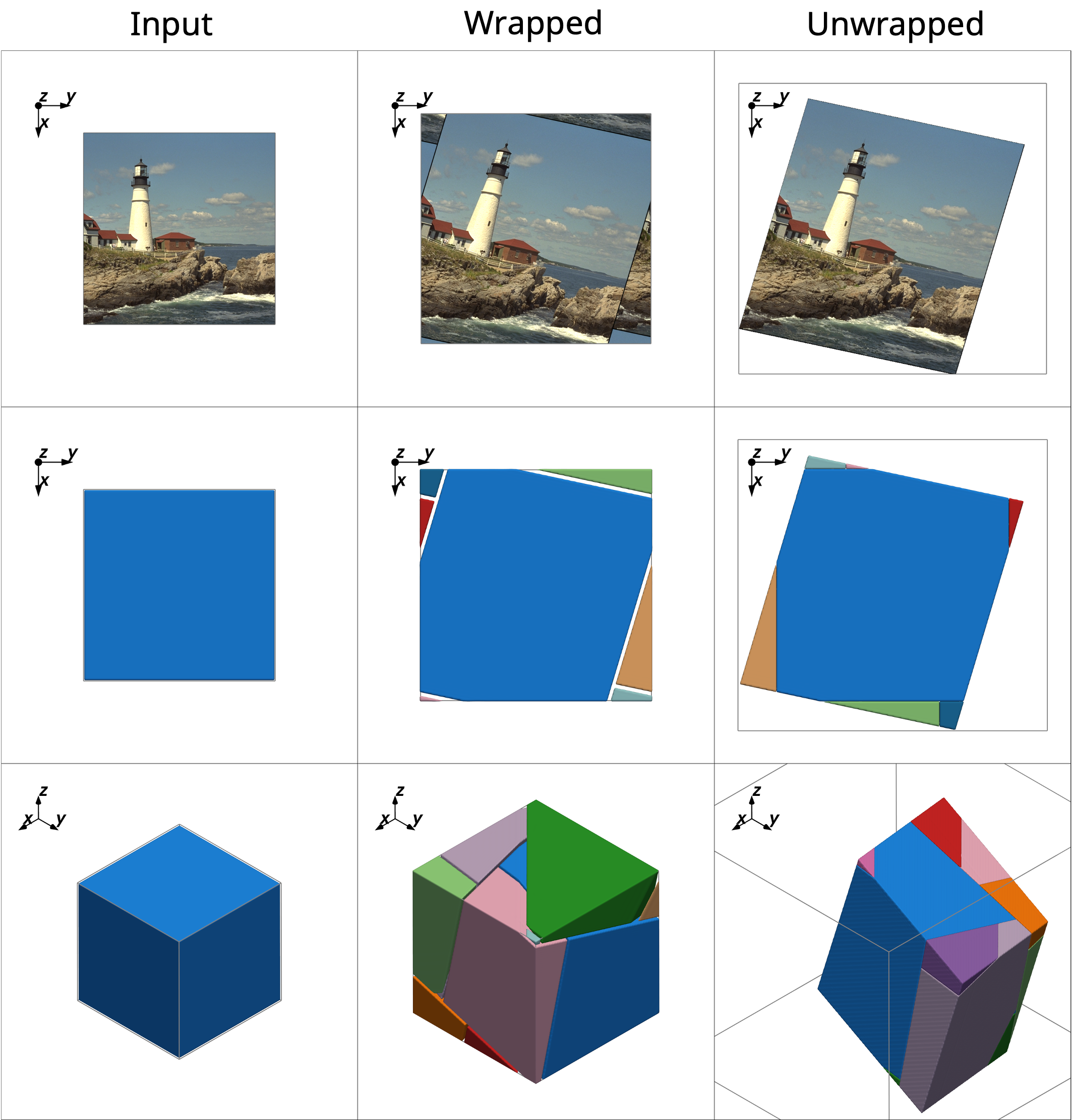}
    \caption{Unwrapping of wrap-around effects for transformations in the $xy$-plane (top and middle rows) and in 3D (bottom row). Left: input data. Center: result of the affine transformation computed on the original grid without zero-padding. Parts of the transformed data that leave the grid re-enter on the opposite side due to the periodicity of the DFT. Right: result after unwrapping, where each wrapped pixel or voxel is mapped back to its true position in the enlarged output domain (gray frame). The RGB lighthouse image is treated as a 3D array with the color channels along $z$. In the middle and bottom rows, the homogeneous square and cube are colored by segment to show where each wrapped part is relocated. The lighthouse test image is taken from the TestImages.jl \cite{TestImagesjl} package and originates from the Kodak Lossless True Color Image Suite.}
    \label{fig:UnwrappingExample}
\end{figure}
%(5.2, -7.3, 0.0)
% Demonstration of affine image transformations using the lighthouse test image (lighthouse.png) from the TestImages.jl package. The original image originates from the Kodak Lossless True Color Image Suite.
% S = (0.2, 0.0, 0.0, 1.2, 1.2, 1.0, 0.3 , 0.0, 0.0) T = (-12.0, 7.5, 0.0) (2D)
% S = (0.2, -0.2, 0.2, 1.2, 1.2, 1.2, 0.3 , 0.3, -0.3) T = (-30.0, 20.0, -20.0) (3D)
Instead of applying zero-padding before the transformation to prevent the wrap-around effects, we present a more efficient approach that avoids enlarging the computational domain, thereby making the computational cost independent of the extent of the applied affine transformation. Rather than treating wrap-around effects as artifacts to be avoided, our method deliberately exploits them. Although wrap-around causes voxels to appear at incorrect spatial locations, their intensity values remain correct. Since a one-to-one correspondence exists between the wrapped and true spatial coordinates, each voxel can subsequently be mapped back to its true position. This idea is illustrated in \autoref{fig:UnwrappingExample}.\\

\noindent The unwrapping is performed successively for each transformation step in reverse order, starting with the final shear $\mathbf M_5$, much like unfolding a sheet of paper layer by layer, gradually revealing the original configuration. For each intermediate transformation, wrapped coordinates are first identified by applying the inverse transformation to all voxel coordinates and checking whether the resulting coordinates lie outside the valid spatial domain. For the shear $\mathbf M_5$, this amounts to computing
\begin{equation*}
    \mathbf M_5^{-1} \vec x =
    \mat{3}{3}{1,0,0,0,1,0,-s_8,-s_9,1}
    \mat{3}{1}{x,y,z}
    = \mat{3}{1}{x,y,z-s_8x-s_9y}.
\end{equation*}
Since only the $z$-coordinate is modified here, only this dimension needs to be considered. If the resulting inverse-transformed coordinate $\,z_{\mathrm{inv}}=z-s_8x-s_9y\,$ lies outside the array coordinate range $[z_{\min},\, z_{\max})$, the corresponding voxel has undergone a wrap-around during the application of $\mathbf M_5$. Its true position must then be recovered by adding or subtracting the corresponding range size (or array size) $N_z=z_{\max}-z_{\min}$. Supplementary Material, Figure 8, provides a schematic illustration of this procedure. Moreover, the coordinate may have undergone multiple wrap-arounds in this dimension if it was mapped beyond the domain by more than one range size $N_z$. This number of wraps can be obtained directly from the inverse-transformed coordinate using the floor function $\lfloor \cdot \rfloor$, allowing the coordinate to be shifted back by the corresponding multiple of $N_z$. The derived correction is then given by
\begin{align*}
    m&=-\left\lfloor\frac{z_{\mathrm{inv}}-z_{\min}}{N_z}\right\rfloor,\\
    z^{\mathrm{uw}}&=z+mN_z,
\end{align*}
where $z^{\mathrm{uw}}$ is the unwrapped (true) coordinate. The same principle applies to all subsequent transformation steps in reverse order. Importantly, corrective shifts of voxels determined at intermediate stages must be propagated through all subsequent transformations to account for their effect on the final coordinates. The complete mathematical derivation and the individual correction steps are provided in the Supplementary Material, Section B.\\

\noindent It is important to note that the unwrapping procedure is only applicable to transformed volumes in which no parts have been lost. If portions of the volume are mapped outside the spatial domain as a result of scaling, the lost information cannot be recovered through unwrapping, potentially resulting in gaps in the result. This may occur, when applying the scaling via chirp-$z$ transforms with a scaling factor exceeding one.

\section{Experiments}
In the following, we present two numerical experiments. First, we evaluate the proposed unwrapping method by comparing its runtime and memory consumption to those of conventional zero-padding. Second, we compare the accuracy and runtime of the two approaches for scaling in the Fourier domain, namely Fourier domain cropping or expansion and flexible scaling using CZTs, and relate them to the CZT-based rotation of Pflugfelder and Scharr~\cite{Pflugfelder}.\\

\noindent All benchmarks were run on a MacBook Pro with an Apple M5 Pro (15 CPU cores, \SI{48}{GB} unified memory) under \mbox{macOS}~26.6, using Julia 1.13.1, FFTW.jl 1.10.0 and \texttt{Float32} precision.

\subsection{Padding vs. Unwrapping}
\begin{figure}
    \centering
    \includegraphics[width=0.96\linewidth]{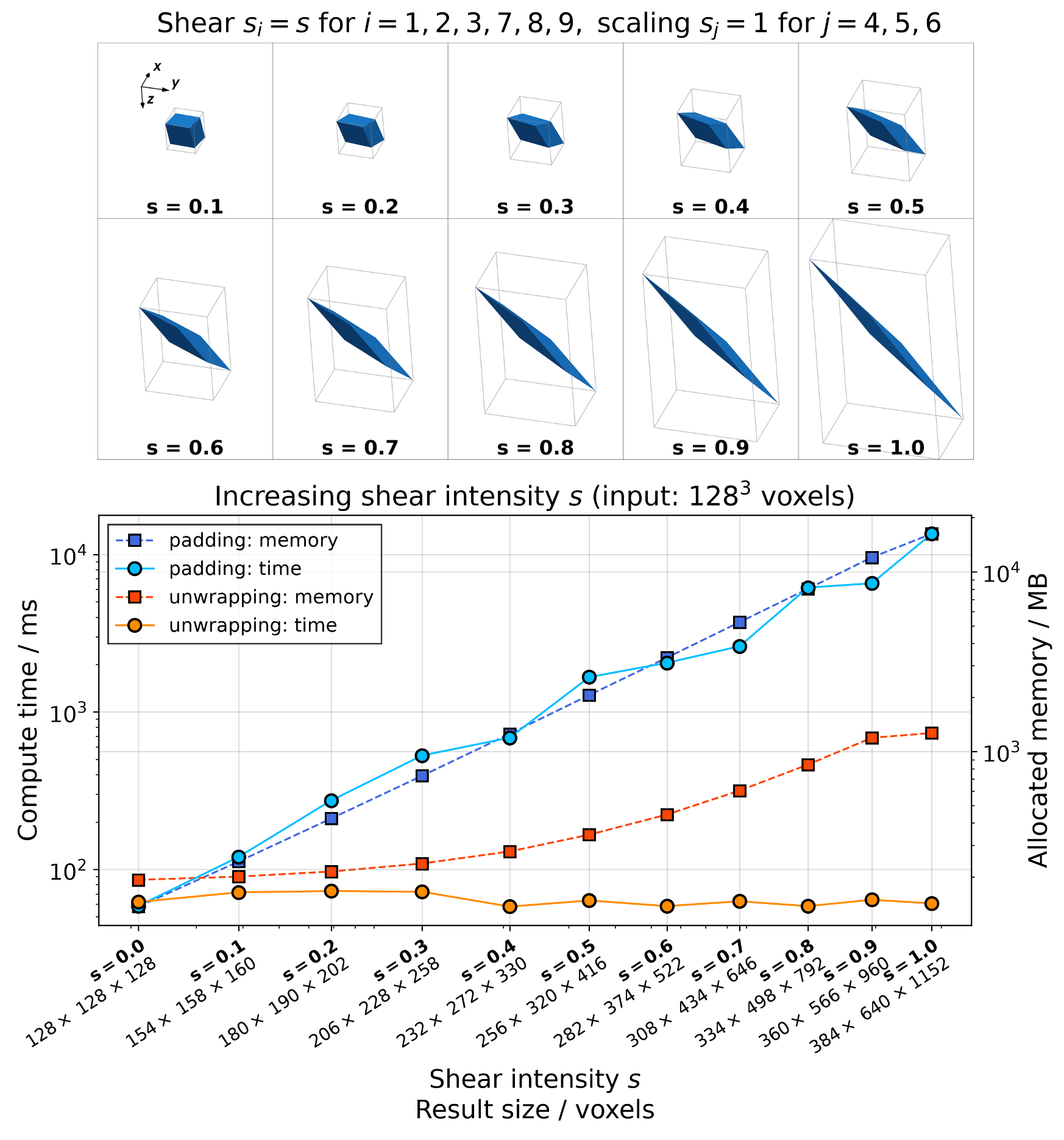}
    \caption{Comparison of zero-padding and unwrapping for a ${128 \times 128 \times 128}$ volume under increasing shear intensity $s$ $(\vec{s} = (s_1, \dots, s_9) = (s, s, s, 1, 1, 1, s, s, s))$. Top: transformed volumes for $s = 0.1, 0.2, \dots, 1$, with the extent of the result shown as a wireframe. Bottom: median computation time (circles, solid lines, left axis) and allocated memory (squares, dashed lines, right axis), both on a logarithmic scale. The $x$-axis shows the total number of output voxels on a logarithmic scale; each tick is labeled with the dimensions of the output volume and the shear intensity $s$ that produced it. The runtime of unwrapping remains nearly constant, while the runtime and memory consumption of zero-padding grow rapidly with the size of the output volume.}
    \label{fig:unwraping_vs_padding}
\end{figure}
We first evaluate the performance of the unwrapping approach in comparison to conventional initial zero-padding. To this end, we generate a $128 \times 128 \times 128$ volume with random \texttt{Float32} entries and apply a sequence of transformations with increasing shear intensity. To avoid additional time dependencies introduced by Fourier-domain scaling and chirp-$z$ transforms, we set all scaling coefficients to one ($s_4=s_5=s_6=1$) and vary all shear parameters simultaneously, such that
$$
s_1=s_2=s_3=s_7=s_8=s_9=s.
$$
We consider shear intensities $s \in \{0, 0.1, 0.2, \ldots, 1.0\}$. As the shear intensity increases, the transformed volume becomes increasingly stretched, resulting in a considerable growth of its bounding box. This effect is illustrated in the top part of \autoref{fig:unwraping_vs_padding}. For each transformation, we measure the computation time and allocated memory using both zero-padding prior to the transformation and unwrapping the result afterward. In both cases, the resulting volumes have identical dimensions, ensuring that the two approaches produce results of comparable size. The reported computation times are medians over $10$ benchmark runs, measured with BenchmarkTools.jl, excluding compilation time. The resulting computation times and memory requirements for the different shear intensities are shown in the bottom part of \autoref{fig:unwraping_vs_padding}.\\
\noindent As expected, the runtime of unwrapping remains largely independent of the extent of the applied transformation. At no shear $s=0$, unwrapping introduces a small computational overhead ($\SI{62.14}{ms}$ vs. $\SI{58.69}{ms}$), as all coordinates still need to be checked for potential wrap-arounds. However, as the shear intensity increases, the performance difference becomes increasingly pronounced. While the runtime of zero-padding grows rapidly, reaching $\SI{13502.85}{ms} ~(\SI{13.5}{s})$ at joint shear intensity $s=1$, unwrapping maintains an almost constant runtime of approximately $60-\SI{73}{ms}$ throughout the experiment. A similar trend can be observed for memory consumption: at $s=1$, zero-padding requires $\SI{16.24}{GB}$, compared to only $\SI{1.26}{GB}$ for unwrapping. This corresponds to a speedup of more than $200$ times and a memory reduction of over 92\%. \\

\begin{figure}
    \centering
    \includegraphics[width=0.98\linewidth]{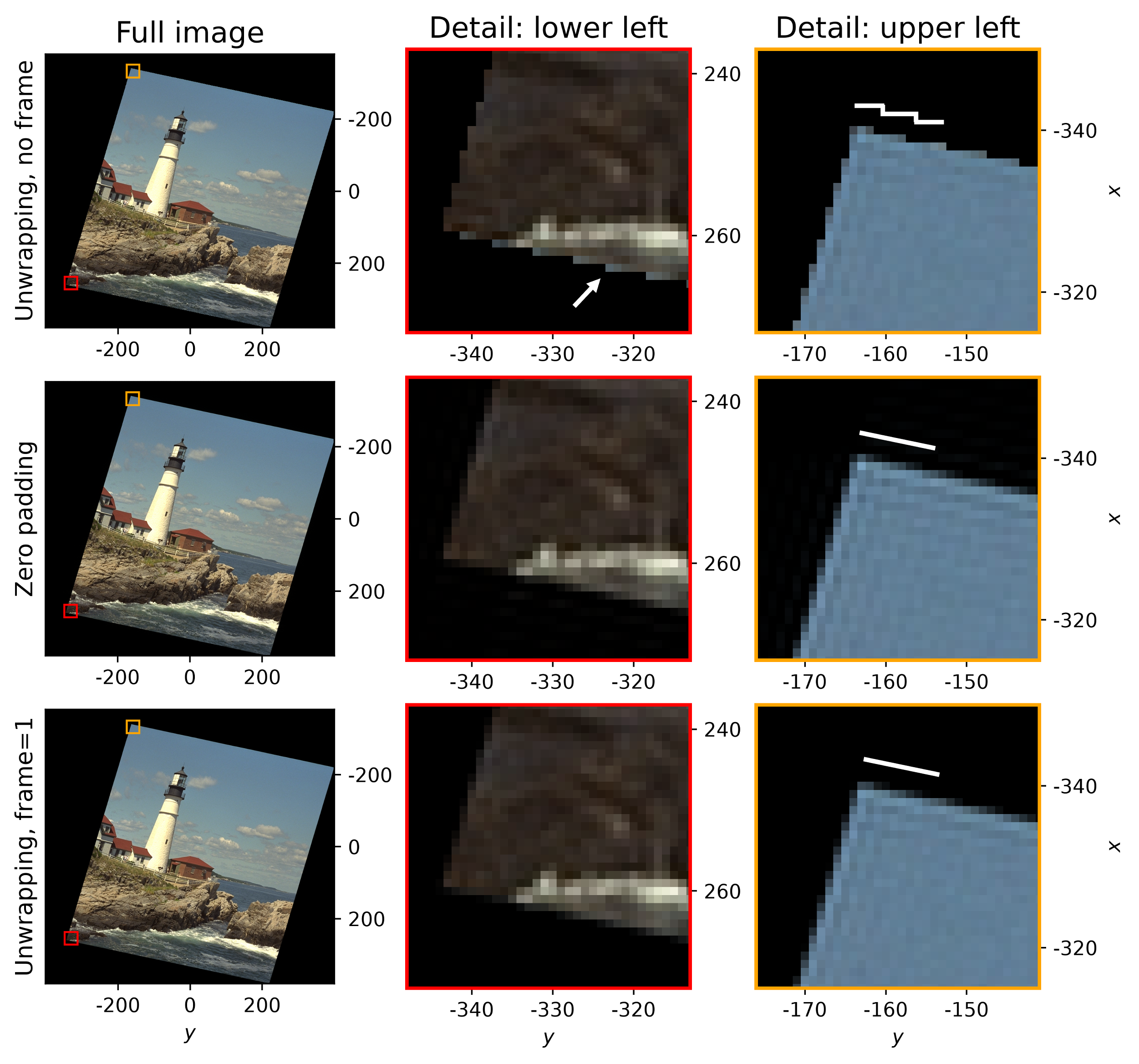}
    \caption{Boundary behavior of unwrapping and zero-padding for the transformed lighthouse test image (cf.~\autoref{fig:UnwrappingExample}). Left column: full transformed image; middle and right columns: magnified details of the lower-left (red) and upper-left (orange) corner regions, with axes in pixel coordinates. White lines indicate the course of the upper image edge. Top row: unwrapping without a frame produces pixel-wise stepped edges due to discrete shift decisions, as well as boundary artifacts (arrow) caused by the periodic connection of opposite image edges. Middle row: zero-padding prior to the transformation yields smooth, interpolated edges. Bottom row: unwrapping after adding a one-pixel frame of zeros removes the boundary artifacts and yields smooth edges comparable to zero-padding.}
    %\caption{Boundary behavior of unwrapping and zero-padding for the transformed lighthouse test image (cf.~\autoref{fig:UnwrappingExample}). Left: full transformed image; middle and right: magnified details of the lower-left (red) and upper-left (orange) corner regions, with axes in pixel coordinates. Top: unwrapping without a frame produces voxel-wise stepped edges (white lines) due to discrete shift decisions and boundary artifacts (arrows) caused by the periodic connection of opposite image edges. Middle: zero-padding prior to the transformation yields smooth, interpolated edges. Bottom: unwrapping after adding a frame of zeros with a width of one pixel removes the boundary artifacts.}
    \label{fig:unwrappingDetails}
\end{figure}

\noindent A qualitative difference between the two approaches becomes visible at the boundaries of the transformed data. Since unwrapping decides for each voxel individually where it is shifted, the edges of the result are less smooth than with zero-padding, where the boundary emerges from the interpolation of the transformed signal with the surrounding zeros. In addition, the periodic boundary conditions of the Fourier-based transformation connect opposite edges of the input data. As a result, intensities from one side of the image can appear along the opposite edge after unwrapping, causing boundary artifacts, as shown in the top row of \autoref{fig:unwrappingDetails}. These artifacts can easily be avoided by adding a frame of zeros around the data before the transformation. Even a frame width of a single voxel suffices to separate the opposite edges and remove the artifacts, as shown in the bottom row of \autoref{fig:unwrappingDetails}. Since this enlarges the volume by only two voxels per dimension, the additional computational cost is negligible compared to full zero-padding.

\subsection{Fourier Scaling vs. CZT-based Scaling}

\begin{figure*}[htbp]
    \centering
    \begin{minipage}[c]{0.71\textwidth}
        \centering
        \captionof{table}{Accuracy and runtime of rotating the MRI root volume (\autoref{fig:roots}) about the $z$-axis in $32$ steps of $11.25^\circ$, for two padded sizes. Runtimes are the median time per step and the total time, both single-threaded on the CPU. Bold marks the best accuracy and time for each size.}
        % \captionof{table}{Accuracy and runtime of rotating the MRI root volume (\autoref{fig:roots}) about the $z$-axis in $N=32$ steps of $11.25^\circ$ for two padded volume sizes. RMSE (in \%) and PSNR (in dB) are computed between the final result and the original volume, following~\cite{Pflugfelder}. The runtime is given as the median time of one rotation step and as the total time of all $32$ steps, measured on the CPU using a single thread. The method of Pflugfelder and Scharr is applied slice-wise in Python; our methods transform the whole volume in Julia. The best accuracy for each padded size is highlighted in bold.}
        \label{tab:function_ft_vs_czt}
        \resizebox{\linewidth}{!}{%
        \setlength{\tabcolsep}{4pt}
        \begin{tabular}{l c
                        S[table-format=1.3]
                        S[table-format=2.3]
                        S[table-format=3.1]
                        S[table-format=2.2]}
        \toprule
        & & \multicolumn{2}{c}{Accuracy} & \multicolumn{2}{c}{Runtime} \\
        \cmidrule(lr){3-4} \cmidrule(lr){5-6}
        Method & Padded size & {RMSE (\%)} & {PSNR (dB)} & {One step (ms)} & {Total (s)} \\
        \midrule
        CZT Pflugfelder \& Scharr \cite{Pflugfelder} & \multirow{4}{*}{$273 \times 273 \times 15$} & 1.479 & 55.527 & 321.2 & 10.08 \\
        CZT             & & 1.519 & 55.293 & 123.7 &  4.78 \\
        CZT + lowpass   & & \textbf{1.197} & \textbf{57.364} & 125.7 &  4.80 \\
        Fourier scaling & & 8.493 & 40.342 &  \textbf{29.6} &  \textbf{1.27} \\
        \midrule
        CZT Pflugfelder \& Scharr \cite{Pflugfelder} & \multirow{3}{*}{$312 \times 306 \times 15$} & 1.515 & 55.317 & 910.2 & 28.72 \\
        CZT + lowpass   & & 1.219 & 57.207 & 193.0 &  5.77 \\
        Fourier scaling & & \textbf{1.197} & \textbf{57.365} &  \textbf{25.9} &  \textbf{1.16} \\
        \bottomrule
        \end{tabular}%
        }
    \end{minipage}%
    \hfill
    \begin{minipage}[c]{0.27\textwidth}
        \centering
        \vspace{0.4cm}
        \includegraphics[width=0.8\linewidth]{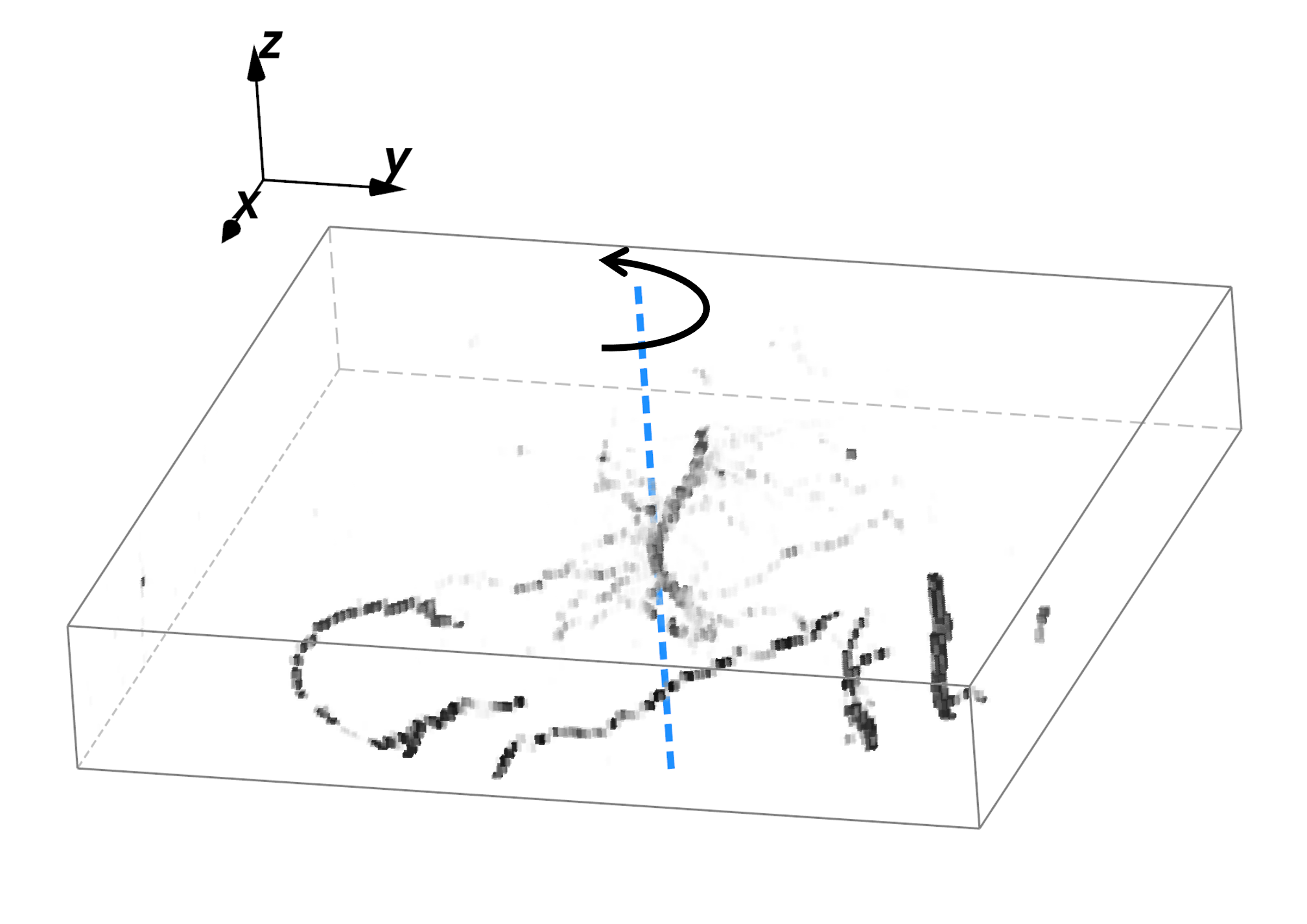}
        \caption{MRI volume of plant roots ($192 \times 192 \times 15$ voxels) from Pflugfelder and Scharr~\cite{Pflugfelder}, used for the rotation experiment. The blue dashed line marks the rotation axis, which is parallel to the $z$-axis.}
        \label{fig:roots}
    \end{minipage}
\end{figure*}

Next, we compare the accuracy and runtime of our transformation methods on real measurement data. Pflugfelder and Scharr~\cite{Pflugfelder} have already shown that CZT-based rotation is clearly more accurate than conventional interpolation methods. Since our CZT implementation reproduces their results, we do not repeat the comparison to interpolation here and instead compare our methods directly to their CZT-based approach, implemented in Python. All runtimes were measured on a CPU using a single thread. As test data, we use the MRI volume of plant roots from Pflugfelder and Scharr~\cite{Pflugfelder} with a size of $192 \times 192 \times 15$ voxels, shown in \autoref{fig:roots}. We rotate the volume about the $z$-axis in $N=32$ consecutive steps of $360^\circ/32 = 11.25^\circ$ each, such that the final result should coincide with the original volume. Since the method and implementation of Pflugfelder and Scharr is restricted to 2D, it is applied to each $xy$-slice separately, whereas our methods rotate the volume as a whole. The volume is zero-padded beforehand, either to $273 \times 273 \times 15$ voxels, the minimum size required to contain the volume in every rotation step, or to $312 \times 306 \times 15$ voxels, which is explained later.\\

\noindent To quantify the accuracy, we compare the final result $g$ with the original volume $f$ using the root-mean-square error (RMSE)
\begin{equation*}
  \mathrm{RMSE} = \sqrt{\frac{1}{|\Omega|}\sum_{\vec{x}\in\Omega}\left|f(\vec{x})-g(\vec{x})\right|^2},
\end{equation*}
where $\Omega$ denotes the set of all voxels. Following Pflugfelder and Scharr~\cite{Pflugfelder}, we report the RMSE relative to the mean signal intensity, $\mathrm{RMSE}_{\%} = 100\,\mathrm{RMSE}/I_\mathrm{sig}$. Here, $I_\mathrm{sig}$ is the mean of $|f|$ over all signal voxels, i.e., voxels with $|f| > 6\sigma$, where the noise level $\sigma$ is obtained from a Rayleigh fit to the intensity histogram. In addition, we report the peak signal-to-noise ratio (PSNR)
\begin{equation*}
  \mathrm{PSNR} = 20\log_{10}\left(\frac{\max_{\vec{x}\in\Omega}|f(\vec{x})|}{\mathrm{RMSE}}\right)\,\mathrm{dB}.
\end{equation*}
For the runtime, we report the median time of a single rotation step applied to the whole volume as well as the total time of the full rotation sequence. The results are summarized in \autoref{tab:function_ft_vs_czt}.\\

\noindent For the padded size of $273 \times 273 \times 15$, our CZT method achieves almost the same accuracy as the implementation of Pflugfelder and Scharr ($\SI{1.519}{\%}$ vs. $\SI{1.479}{\%}$ RMSE), which confirms that we reproduce their results. The slightly higher error of our method is likely due to the different decompositions of the rotation used by the two methods. %: while Pflugfelder and Scharr decompose the rotation into three matrices, our decomposition consists of up to five factors, each introducing additional rounding errors. 
As expected, applying a lowpass filter further improves the accuracy of our method, reducing the RMSE to $1.197\,\%$ and increasing the PSNR to $\SI{57.36}{dB}$, at a negligible additional cost of about $\SI{2}{ms}$ per step.\\

\begin{figure}
    \centering
    \includegraphics[width=\linewidth]{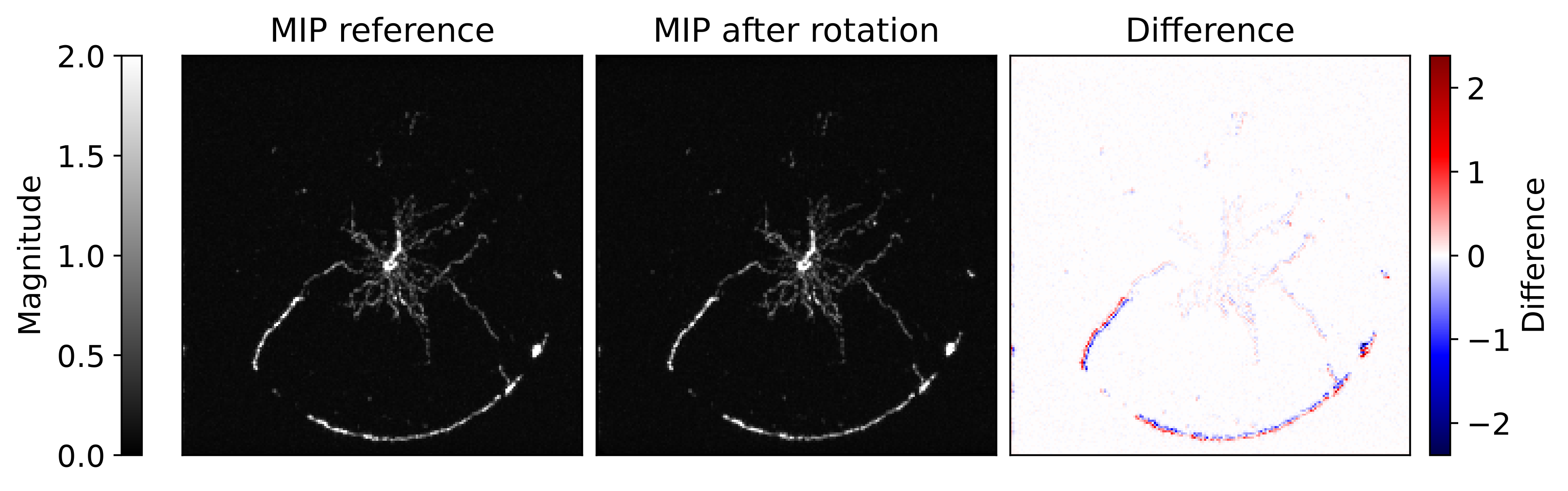}
    \caption{Maximum intensity projections (MIP) along the $z$-axis of the original MRI root volume (left) and of the result after $32$ rotation steps using Fourier scaling with a padded size of $273 \times 273 \times 15$ (middle), together with their difference (right). The pairs of positive and negative differences along the outer roots indicate a displacement caused by the rounding of the scaling factors, which increases with the distance from the rotation axis.}
    \label{fig:FourierScalingDiff}
\end{figure}

\noindent Fourier scaling is by far the fastest method with around $\SI{30}{ms}$ per rotation step, but at this padding size its accuracy is considerably lower ($\SI{8.493}{\%}$ RMSE). This is not caused by an inaccurate computation, but by the fact that Fourier scaling can only realize a discrete set of scaling factors, so the realized scaling deviates from the intended one. This is the case whenever the product of the scaling factor and the array size is not an integer. Over the $32$ rotation steps, these deviations accumulate and lead to a slight displacement of structures. In \autoref{fig:FourierScalingDiff}, this appears as pairs of positive and negative differences along the roots. The problem can be circumvented, for instance, by choosing a padded size for which the products of the occurring scaling factors and the array size are close to integers, so that the intended scaling is realized almost exactly. For this particular transformation and data size, this is the case for a padded size of $312 \times 306 \times 15$, for which the Fourier scaling method achieves the best accuracy of all methods ($1.197\,\%$ RMSE, $\SI{57.37}{dB}$ PSNR) while still being the fastest method with $\SI{25.9}{ms}$ per step. For other transformations and data sizes, the optimal padded size differs accordingly. 

\section{Conclusion and Outlook}
We presented a Fourier-based method for performing a fast general affine transformation on 3D data. It factorizes the transformation into four shears, one scaling and one translation. In terms of Fourier transforms, the whole affine transformation needs only a single forward and inverse 3D Fourier transform, and achieves ideal sinc interpolation without spatial-domain resampling. The two scaling variants offer a trade-off. Chirp-$z$ transforms realize arbitrary scaling factors and, combined with low-pass filtering, gave the highest accuracy. Fourier cropping/expansion is considerably faster, and it is equally accurate when the padded size makes the products of scaling factors and array dimensions close to integers. The implemented unwrapping procedure removes the need for large zero-padding. Runtime and memory become essentially independent of the transformation’s spatial extent, and boundary artifacts can be suppressed by adding a one-voxel zero frame. \\

\noindent This framework applies beyond spatial transformations of image volumes. One example is the unmixing of two-channel fluorescence data by orthogonalizing their 2D joint intensity histogram. This amounts to a rotated shear of the histogram. The proposed method can perform such transformations accurately and without interpolation artifacts, well preserving the total counts. However, this histogram example also shows the clear limitations. Sinc-based interpolations are meant to be used with band-limited data, whereas histograms are by design not band-limited and their affine transformation will then show artifacts, such as apparent negative values.\\
Several generalizations of the method are possible. The shears are implemented as coordinate-dependent phase factors that are linear in the coordinates. Phase factors that depend non-linearly on the coordinates would extend the method to non-linear, i.e. warping deformations. Because the data pass through the full three-dimensional Fourier domain during the transformation, many operations can be added at almost no cost. Filters such as low-pass, band-pass, or deconvolution filters reduce to one more multiplication with the spectrum. Like spatially varying shears and zooms, these filters can also be applied with spatially varying coefficients, effectively realizing a spatially varying convolution. Also, projections of the transformed volume follow from the Fourier slice theorem: they are obtained from a central slice of the spectrum, so the inverse transform along the projection axis can be skipped. It remains to be worked out in detail, which class of transformations can be realized in this way and which transformations need extra computational effort. The factorization into single-axis shears and one scaling is not specific to three dimensions. Similar decompositions could be derived for $N$-dimensional data. \noindent Finally, the sequential structure of the decomposition allows intermediate results to be reused. When several transformations share their first operations, these operations need to be computed only once, and only the remaining steps must be computed separately.

\section*{Acknowledgments}
We thank Daniel Pflugfelder and Hanno Scharr for kindly providing the MRI data of plant roots and the implementation of their CZT-based method, which enabled the comparison presented in this work, and Hauke Rehr for discussion.

\bibliographystyle{IEEEtran}
\bibliography{references}


% \begin{IEEEbiographynophoto}{Rahel M. Koch}

% \begin{IEEEbiographynophoto}{Wenyi Li}

% \begin{IEEEbiographynophoto}{Georg Gläser}

% \begin{IEEEbiographynophoto}{Rainer Heintzmann}

\vfill

\clearpage
\onecolumn
\appendices
%\section*{Supplementary Material}
\begin{center}
    {\LARGE{Supplementary Material}}
\end{center}
% \documentclass[lettersize,journal,onecolumn]{IEEEtran}
% % \documentclass{article}
% \usepackage{amsmath,amsfonts}
% \usepackage{algorithmic}
% \usepackage{algorithm}
% \usepackage{array}
% \usepackage[caption=false,font=normalsize,labelfont=sf,textfont=sf]{subfig}
% \usepackage{textcomp}
% \usepackage{stfloats}
% \usepackage{url}
% \usepackage{verbatim}
% \usepackage{graphicx}
% \usepackage{cite}
% \hyphenation{op-tical net-works semi-conduc-tor IEEE-Xplore}
% \usepackage{titlesec}
% \usepackage{xurl}
% \usepackage{hyperref}

% % shortcut for pmatrix
% \usepackage{xparse}
% \ExplSyntaxOn
% \NewDocumentCommand{\mat}{m m m}{%
%   \seq_set_from_clist:Nn \l_tmpa_seq {#3}
%   \begin{pmatrix}
%     \int_step_inline:nn {#1} {
%       \int_step_inline:nn {#2} {
%         \seq_item:Nn \l_tmpa_seq { (##1-1)*#2+####1 }
%         \int_compare:nNnT { ####1 } < { #2 } { & }
%       }
%       \int_compare:nNnT { ##1 } < { #1 } { \\ }
%     }
%   \end{pmatrix}
% }
% \ExplSyntaxOff

% \def\thesection{\alph{section}}

% \renewcommand{\figureautorefname}{Fig.}
% \let\oldeqref\eqref
% \renewcommand{\eqref}[1]{Eq.~\oldeqref{#1}}

% % fortführende equation numbers, figure numbers, ..., je nach ende der nummerierung vom main Paper
% \setcounter{equation}{10} % <- change
% \setcounter{figure}{7} % <- change

% \begin{document}

% \title{\huge{Supplementary Material} \\ \Large{Accurate 3D Affine Transformations via Fourier-Domain Operations}}
% \author{Rahel M. Koch, Wenyi Li, Georg Gläser, Rainer Heintzmann}
% \maketitle

\section{Counterexample for SVD into symmetric matrices}
Pflugfelder and Scharr \cite{Pflugfelder} present a mathematical framework for near lossless affine transformations in arbitrary dimensions, that is based on singular value decomposition (SVD) and chirp-$z$ transforms. This derivation relies on the existence of a (signed permutation) matrix $\mathbf{P}$, satisfying $\mathbf{P}^{-1}=\mathbf{P}^{\mathsf T}$, such that 
\begin{align}\label{equ:Pcondition}
\left(\mathbf{P}^{\mathsf T}\mathbf{R}\right)^{\mathsf T}
=\mathbf{P}^{\mathsf T}\mathbf{R}
\end{align}
for an arbitrary matrix $\mathbf{R}$, defining the linear part of the affine transformation. If no such $\mathbf{P}$ exists, the authors propose decomposing $\mathbf{R}$ using the singular value decomposition, yielding two matrices, $\mathbf{U_1}$ and $\mathbf{U_2}$, and a diagonal matrix $\mathbf{S}$, such that $\mathbf{R} = \mathbf{U_2} \mathbf{S}\mathbf{U_1}$. Their approach relies on the symmetry of $\mathbf{U_1}$ and $\mathbf{U_2}$, such that \eqref{equ:Pcondition} is satisfied for both matrices with $\mathbf{P}$ being the identity. The general transformation procedure can then be decomposed into three successive transformations corresponding to $\mathbf{U_1}$, $\mathbf S$, and $\mathbf{U_2}$. While this symmetry property of $\mathbf{U_1}$ and $\mathbf{U_2}$ holds in 2D, it does not hold in general for dimensions greater than two, contrary to what is stated in \cite{Pflugfelder}. The following counterexample demonstrates this:\\
Consider the following randomly generated real $3\times 3$ matrix
\begin{align*}
    \mathbf{R} = 
    \begin{pmatrix}
        2.78 & 3.39 & 1.9 \\
        0.46 & 0.4  & 1.47 \\
        1.9  & 4.79 & 0.44 \\
    \end{pmatrix}.
\end{align*}
Its singular value decomposition is given by $\mathbf{R} = \mathbf{U_2} \mathbf{S} \mathbf{U_1}$ where
\begin{align*}
    \mathbf{U_2} = 
    \begin{pmatrix}
    -0.67 & 0.51  &  0.54 \\
    -0.14 & 0.63  & -0.77 \\
    -0.73 & -0.59 & -0.35 \\
    \end{pmatrix}, 
    \; \mathbf{S}= 
    \begin{pmatrix}
    6.94 & 0.0  & 0.0 \\
    0.0  & 1.93 & 0.0 \\
    0.0  & 0.0  & 0.57 \\
    \end{pmatrix},
    \; \text{and } \mathbf{U_1} = 
    \begin{pmatrix}
    -0.48 & -0.84 & -0.26 \\
    0.3  & -0.44 & 0.85  \\
    0.82  & -0.33 & -0.46 \\
    \end{pmatrix}.
\end{align*}
All matrix entries are rounded here for presentation. Neither $\mathbf{U_1}$ nor $\mathbf{U_2}$ is symmetric. Moreover, for neither $\mathbf{U_1}$ nor $\mathbf{U_2}$ is there a signed permutation matrix, $\mathbf{P_1}$ or $\mathbf{P_2}$, respectively, that satisfies \eqref{equ:Pcondition}. The Julia code used to test all possible signed permutation matrices is available in our GitHub repository (\url{https://github.com/RainerHeintzmann/AffineTransformsFT.jl}).

\section{Unwrapping procedure}
\subsection*{Introduction}
The use of Fourier transforms to compute affine transformations inherently introduces wrap-around artifacts. This results from the implicit assumption of periodicity of the data in the spatial domain, which is required for the application of the discrete Fourier transform. Shear and translation operations can cause portions of the transformed data to extend beyond the original domain boundaries, causing these portions to wrap around to the opposite side of the domain. A straightforward approach to prevent such artifacts is to zero-pad the data prior to transformation, thereby enlarging the computational domain sufficiently to accommodate the transformed data without exceeding its boundaries. However, this approach can substantially increase the computational cost, as the required padding may considerably increase the data size and, consequently, the computational complexity of the subsequent 3D Fourier transform and its inverse.\\

\noindent Our alternative approach does not attempt to prevent such wrap-arounds. Although the wrap-around causes the data points to be assigned to incorrect spatial locations, their intensity values remain correct. Since a one-to-one correspondence exists between the wrapped and true coordinates, each point can therefore be mapped back to its correct spatial position. In this section, we derive the resulting displacements and formulate the corresponding correction procedure.

\subsection*{Wrap-around}
The complete three-dimensional affine transformation, after decomposing the linear part into four shear matrices $(\mathbf M_1, \mathbf M_2,$ $\mathbf M_4, \mathbf M_5)$ and one scaling matrix $(\mathbf M_3)$, is given by
\begin{align*}
    \vec x\,' = \mathbf{M}_5 \mathbf{M}_4 \mathbf{M}_3 \mathbf{M}_2 \mathbf{M}_1 \vec x + \mathbf{T},
\end{align*}
or explicitly
\begin{align*}
    \mat{3}{1}{x',y',z'} = 
    \mat{3}{3}{1,0,0,0,1,0,s_8,s_9,1} 
    \mat{3}{3}{1,0,0,s_7,1,0,0,0,1} 
    \mat{3}{3}{s_4,0,0,0,s_5,0,0,0,s_6} 
    \mat{3}{3}{1,0,0,0,1,s_3,0,0,1} 
    \mat{3}{3}{1,s_1,s_2,0,1,0,0,0,1} 
    \mat{3}{1}{x,y,z} 
    + \mat{3}{1}{t_1,t_2,t_3}
\end{align*}
where $\vec{x} = (x,y,z)^T \in \mathbb{R}^3$ and $\vec{x}\,' = (x',y',z')^T \in \mathbb{R}^3$ denote the initial and final spatial coordinates, $s_i \in \mathbb{R}$ for $i=1,\ldots,9$ define the shear and scaling parameters, and $t_j \in \mathbb{R}$ for $j=1,2,3$ denote the translation parameters. For efficient implementation, we rearrange the translation such that it is applied after the second shear, while preserving the overall affine transformation. This yields the following equivalent formulation:
\begin{align} \label{equ:affineTrafo}
    \vec x\,' = \mathbf{M}_5 \mathbf{M}_4 \mathbf{M}_3 \left[ \mathbf{M}_2 \mathbf{M}_1 \vec x + \tilde{\mathbf{T}} \right]
    \quad \text{for} \quad
    \tilde{\mathbf T} = \mathbf M_3^{-1} \mathbf M_4^{-1} \mathbf M_5^{-1} \mathbf T.
\end{align}
If the feasible ranges of the three initial pixel coordinates $x$, $y$, and $z$ are given by
\begin{align*}
    [x_{\min}, x_{\max}), \quad 
    [y_{\min}, y_{\max}), \quad \text{and} \quad 
    [z_{\min}, z_{\max}),
\end{align*}
with corresponding range sizes
\begin{align*}
    N_x = x_{\max}-x_{\min}, \quad
    N_y = y_{\max}-y_{\min}, \quad \text{and} \quad
    N_z = z_{\max}-z_{\min},
\end{align*}
then, for each shear and translation operation computed via Fourier transforms, a wrap-around artifact occurs whenever a coordinate is mapped beyond the corresponding boundary. Considering first only the shear transformation defined by $\mathbf M_1$, each coordinate $\vec x = (x,y,z)^T \in [x_{\min}, x_{\max}) \times [y_{\min}, y_{\max}) \times [z_{\min}, z_{\max})$ is mapped to 
$$
\vec x \mapsto \mathbf M_1 \vec x = \mat{3}{3}{1,s_1,s_2,0,1,0,0,0,1} \mat{3}{1}{x,y,z} =\mat{3}{1}{x+s_1y+s_2z,y,z} =: \mat{3}{1}{x_1,y_1,z_1} = \vec x_1.
$$
% Using Fourier transforms without padding, this results in a wrap-around, is 
% $(x_1,y_1,z_1)^T=(x+s_1y+s_2z,\;y,\;z)^T$. 
If the resulting $x$-coordinate $x_1$ reaches or exceeds the upper boundary $x_{\max}$, the coordinate wraps around to the lower end of the feasible range. This wrap-around can be expressed mathematically by subtracting the corresponding integer range size $N_x$. Conversely, if the transformed coordinate falls below the lower boundary $x_{\min}$, the coordinate wraps around to the upper end of the feasible range, leading to the addition of the integer $N_x$. Therefore, the transformation defined by $\mathbf{M}_1$, as computed using Fourier transforms, yields the wrapped coordinate vector
\begin{align*}
    \vec{x}_1^{\,\text{w}} = \mat{3}{1}{x_1^{\text{w}},y_1,z_1}, \quad x_1^{\text{w}} = 
    \begin{cases}
        x_1-N_x, & \text{if }x_1 \geq x_{\max}, \\
        x_1+N_x, & \text{if }x_1 < x_{\min}, \\
        x_1 & \text{otherwise}.
    \end{cases}
\end{align*}
% rather than the $\vec{x}_1$.\\

\begin{figure}
    \centering
    \includegraphics[width=0.5\linewidth]{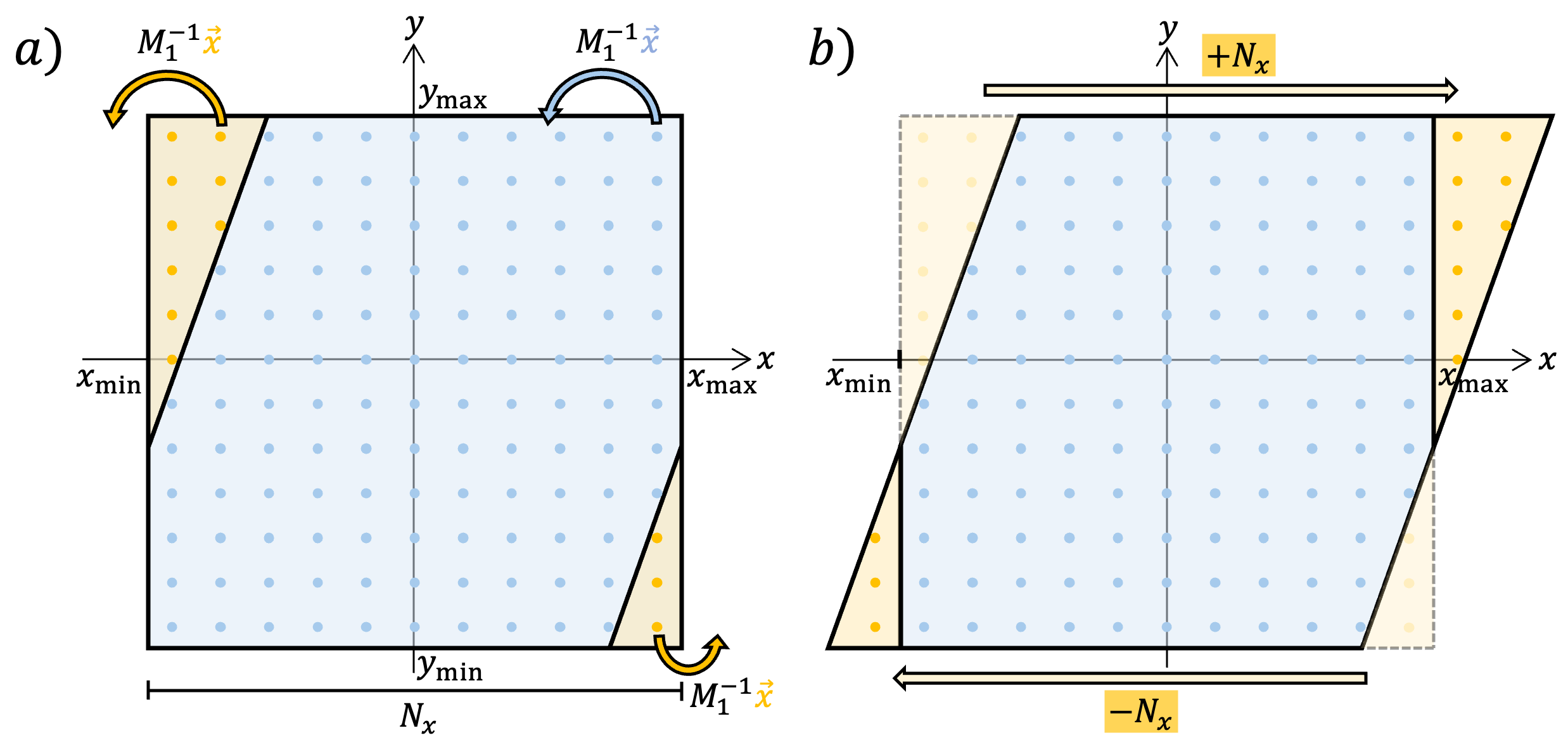}
    \caption{Scheme illustrating the unwrapping concept for an $x$-shear introduced by the matrix $\mathbf M_1$ in 2D. a) If the inverse transformation $\mathbf M_1^{-1}$ maps a coordinate $\vec x$ from the transformed grid (dots) beyond the domain boundaries, the coordinate must be unwrapped (orange). b) The unwrapping is performed by adding or subtracting the range size $N_x$ from its $x$-coordinate.}
    \label{fig:unwrap}
\end{figure}

\noindent The objective is now to recover the corresponding unwrapped coordinate $\vec{x}_1$ from the wrapped coordinate $\vec{x}_1^{\,\text{w}}$ and the known boundaries $x_{\min}$ and $x_{\max}$. This can be achieved by considering the inverse transformation $\mathbf M_1^{-1}$. In general, some coordinate $\vec{x}^{\,\text{w}}$ is identified as wrapped if its inverse-transformed coordinate lies also outside the feasible range. The inverse of the given $x$-shear yields 
%For the $x$-shear currently being considered, the inverse transformation yields 
\begin{align*}
    \mathbf M_1^{-1} \vec x_1^{\, \text{w}} = \mat{3}{3}{1,-s_1,-s_2,0,1,0,0,0,1} \mat{3}{1}{x_1^{ \text{w}},y_1,z_1} = \mat{3}{1}{x_1^{ \text{w}}-s_1y_1-s_2z_1,y_1,z_1}. %=: \mat{3}{1}{x^{\text{w}},y,z}.
\end{align*}
As illustrated in \autoref{fig:unwrap}, if the resulting $x$-coordinate lies below the lower boundary $(x_1^{ \text{w}}-s_1y_1-s_2z_1< x_{\min})$, or above the upper boundary $(x_1^{ \text{w}}-s_1y_1-s_2z_1 \geq x_{\max})$, the coordinate $\vec x_1^{\,\text{w}}$ has undergone wrap-around and must therefore be ''unwrapped'' by adding or subtracting the range size $N_x$ accordingly. Thus, in this example, the correction procedure maps $(x_1^{\text{w}},y_1,z_1)$ to $(x_1^{\mathrm{uw}},y_1,z_1)$, where
\begin{align*}
    x_1^{\text{uw}} =
    \begin{cases}
        x_1^{\text{w}} + N_x, & \text{if } x_1^{\text{w}} - s_1y_1 - s_2z_1 < x_{\min},\\
        x_1^{\text{w}} - N_x, & \text{if } x_1^{\text{w}} - s_1y_1 - s_2z_1 \geq x_{\max}, \\
        x_1^{\text{w}}, & \text{otherwise}.
    \end{cases}
\end{align*} \\

\noindent The coordinate may have undergone multiple wrap-arounds if it was mapped beyond the domain by more than one range size $N_x$. In this case, the inverse transformation reveals the corresponding number $m_1$ of crossings of the domain boundaries as well. This multiplicity $m_1$ must first be determined, and the coordinate must be unwrapped by applying the addition or subtraction of the corresponding multiple of $N_x$. Hence, the unwrapping procedure is modified as follows:
\begin{align} \label{equ:unwrap1trafo}
\begin{split}
        m_1 &= -\left \lfloor \frac{\left(x_1^{\text{w}} - s_1y_1 - s_2z_1\right) - x_{\min}}{N_x} \right \rfloor,\\
        x_1^{\text{uw}} &= x_1^{\text{w}} + m_1 \cdot N_x,
\end{split}
\end{align}
where $\lfloor\cdot\rfloor$ denotes the floor function and $m_1$ is the signed number of range sizes $N_x$ by which the coordinate must be shifted to undo the wrap-around. This expression for $m_1$ in \eqref{equ:unwrap1trafo} is based on the assumption that the feasible ranges are centered at the Fourier center.

%\noindent This complete principle applies similarly to each individual shear and translation transformation.

\subsection*{Unwrapping Successive Transformations}
In order to unwrap the result of the entire affine transformation, i.e., the result of the complete chain of transformations in \eqref{equ:affineTrafo}, we must account for the different coordinate systems associated with each individual transformation and all the subsequent transformations to determine the correct shift for each data point, as data wrapped by an earlier transformation may be wrapped again by successive transformations. Our unwrapping procedure starts with the very last transformation and proceeds step by step in reverse order to find the integer pixel (or voxel) position to assign to.\\

\noindent Let $\vec x_5^{\,\text{w}} = (x_5^{\text{w}},y_5^{\text{w}},z_5^{\text{w}})^T$ denote an arbitrary coordinate obtained after the last transformation $\mathbf{M}_5$, in the already-scaled final domain, defined by
$$
s_4[x_{\min}, x_{\max}) \times s_5[y_{\min}, y_{\max}) \times s_6[z_{\min}, z_{\max}),
$$
where $s\,[a,b) := \{ s u : u \in [a,b) \}$ denotes the scaled interval, i.e.\
$[s a, s b)$ for $s>0$ and $(s b, s a]$ for $s<0$. The objective is to determine the corresponding unwrapped coordinates $(x_5^{\text{uw}},y_5^{\text{uw}},z_5^{\text{uw}})$ by accounting for all five transformations.\\ 
%The task is to determine the corresponding unwrapped coordinates $(x_5^{\text{uw}},y_5^{\text{uw}},z_5^{\text{uw}})$ considering all five transformation.\\

\subsubsection{Unwrapping of the $z$-shear $\mathbf M_5$}
We can determine the unwrapping shift of the final transformation $\mathbf M_5$ in the same way as \eqref{equ:unwrap1trafo}.
The inversion yields
\begin{align} \label{equ:invM5}
    \mathbf M_5^{-1} \vec x_5^{\,\text{w}} = \mat{3}{3}{1,0,0,0,1,0,-s_8,-s_9,1} \mat{3}{1}{x_5^{\text{w}},y_5^{\text{w}},z_5^{\text{w}}} = \mat{3}{1}{x_5^{\text{w}}, y_5^{\text{w}}, z_5^{\text{w}}- s_8x_5^{\text{w}} - s_9y_5^{\text{w}}}.
\end{align}
Therefore, the corrected coordinate is determined by
\begin{align*} 
        m_5 &= -\left \lfloor \frac{(z_5^{\text{w}}- s_8x_5^{\text{w}} - s_9y_5^{\text{w}}) - s_6 z_{\min}}{s_6 N_z} \right \rfloor, \\
        z_5^{\text{uw}_5} &= z_5^{\text{w}} + m_5 s_6 N_z.
\end{align*}
Here, the boundary $s_6 z_{\min}$ and range size $s_6 N_z$ must be considered, as the scaling transformation $\mathbf{M}_3$ has already occurred. The variable $z_5^{\text{uw}_5}$ denotes the result of the unwrapping of the $z$-coordinate only with respect to the transformation $\mathbf{M}_5$. \\

% In order to pass the correct coordinates to the next transformation, $z_5$ itself must also be corrected according to
% $$
% z_4^{\text{uw}} = z_4 + m_z s_6 N_z.
% $$\\

\subsubsection{Unwrapping of the $y$-shear $\mathbf M_4$}
For unwrapping the next transformation defined by $\mathbf{M}_4$, we must consider coordinates prior to the application of $\mathbf{M}_5$. Thus, given the corrected final coordinates $(x_5^{\text{w}},y_5^{\text{w}},z_5^{\text{uw}_5})^T$, the transformation $\mathbf{M}_5$ must first be reversed. Conveniently, these coordinates have already been computed in the previous step \eqref{equ:invM5}; only the correction for $z_5^{\text{w}}$ remains to be added
$$
\vec x_4^{\,\text{w}}
:=\mathbf M_5^{-1} \mat{3}{1}{x_5^{\text{w}},y_5^{\text{w}},z_5^{\text{uw}_5}} 
\overset{\eqref{equ:invM5}}{=}\mat{3}{1}{x_5^{\text{w}}, y_5^{\text{w}}, z_5^{\text{w}} - s_8x_5^{\text{w}} - s_9y_5^{\text{w}}} + \mat{3}{1}{0,0,m_5s_6N_z}.
$$
The wrap-around correction for $\vec x_4^{\,\text{w}}$ introduced by the shear $\mathbf M_4$ then follows analogously to the unwrapping of $\mathbf M_5$. To identify the portions of the data to be shifted, the transformation is first inverted:
\begin{align} \label{equ:invM4}
\mathbf M_4^{-1} \vec x_4^{\,\text{w}} = \mat{3}{3}{1,0,0,-s_7,1,0,0,0,1} \mat{3}{1}{x_4^{\text{w}},y_4^{\text{w}},z_4^{\text{w}}} = \mat{3}{1}{x_4^{\text{w}}, y_4^{\text{w}} - s_7 x_4^{\text{w}}, z_4^{\text{w}}}. %=: \mat{3}{1}{x_4,y_4,z_4} = \vec x_4.
\end{align}
The corresponding unwrapping for the current $y$-coordinate $y_4^{\text{w}}$ is then determined by 
\begin{align*} 
        m_4 &= -\left \lfloor \frac{(y_4^{\text{w}} - s_7 x_4^{\text{w}})- s_5 y_{\min}}{s_5 N_y} \right \rfloor,\\
        y_4^{\text{uw}} &= y_4^{\text{w}} + m_4 s_5 N_y.
\end{align*}
As mentioned above, here we are considering coordinates and their corresponding correction before the application of transformation $\mathbf{M}_5$. To obtain the unwrapping in the final transformed coordinate system, the newly determined shift must likewise be mapped by $\mathbf{M}_5$:
\begin{align*}
    \mathbf M_5 \mat{3}{1}{x_4^{\text{w}},y_4^{\text{uw}},    z_4^{\text{w}}}
    = \mat{3}{3}{1,0,0,0,1,0,s_8,s_9,1} \left[ \mat{3}{1}{x_4^{\text{w}},y_4^{\text{w}},z_4^{\text{w}}} + \mat{3}{1}{0,m_4 s_5 N_y,0}\right] = \mat{3}{1}{x_5^{\text{w}},y_5^{\text{w}},z_5^{\text{uw}_5}}  + \mat{3}{1}{0,m_4 s_5 N_y,s_9m_4 s_5 N_y}.
\end{align*}
This leads to modifications in both the final $y$- and $z$-coordinate
\begin{align*}
    y_5^{\text{uw}_4} &= y_5^{\text{w}}  + m_4s_5N_y ,\\
    z_5^{\text{uw}_{5,4}} &= z_5^{\text{uw}_5} + s_9m_4s_5N_y.
\end{align*}\\

\subsubsection{Unwrapping of the Translation $\tilde{\mathbf T}$} 
Wrap-arounds can arise not only from shearing but also from translation. Importantly, the translation operation is applied before the scaling transformation $\mathbf M_3$. Consequently, the corresponding wrap-around corrections must be determined in the unscaled domain $ [x_{\min}, x_{\max}) \times [y_{\min}, y_{\max}) \times [z_{\min}, z_{\max})$. As in the previous step, the result obtained above in \eqref{equ:invM4} can be used, together with the corresponding correction, again to determine the coordinates prior to the translation $\tilde{\mathbf{T}}$:
% As in the step before, we can use the previous result with the adjustment to compute coordinates prior to the translation $\tilde{\mathbf T}$:
\begin{gather}
    \vec x_3^{\,\text{w}} := \mathbf M_3^{-1} \mathbf M_4^{-1}\mathbf M_5^{-1} \vec x_5^{\text{\,uw}_{5,4}} 
    \overset{\eqref{equ:invM4}}{=} \mat{3}{3}{\frac{1}{s_4},0,0,0,\frac{1}{s_5},0,0,0,\frac{1}{s_6}} \left[ \mat{3}{1}{x_4^{\text{w}}, y_4^{\text{w}} - s_7 x_4^{\text{w}}, z_4^{\text{w}}} + \mat{3}{1}{0,m_4s_5N_y ,0} \right] ,
    \nonumber\\
    \mathbf M_3^{-1}\mathbf M_4^{-1}\mathbf M_5^{-1} \vec x_5^{\text{\,uw}_{5,4}} - \tilde{\mathbf T} 
    = \vec x_3^{\,\text{w}}  - \tilde{\mathbf T} 
    = \mat{3}{1}{x_3^{\text{w}} - \tilde t_1, y_3^{\text{w}} - \tilde t_2, z_3^{\text{w}} - \tilde t_3}. \label{equ:invT}
\end{gather}
The corresponding unwrapping shifts required to correct the three coordinates of $\vec{x}_3^{\,\text{w}}$ are then computed as follows:
\begin{alignat*}{3}
        m_x &= -\left \lfloor \frac{(x_3^{\text{w}} - \tilde t_1) - x_{\min}}{N_x} \right \rfloor, \quad&
        m_y &= -\left \lfloor \frac{( y_3^{\text{w}} - \tilde t_2) - y_{\min}}{N_y} \right \rfloor, \quad&
        m_z &= -\left \lfloor \frac{( z_3^{\text{w}} - \tilde t_3) - z_{\min}}{N_z} \right \rfloor, \\
        x_3^{\text{uw}} &= x_3^{\text{w}} + m_x N_x, &
        y_3^{\text{uw}} &= y_3^{\text{w}} + m_y N_y, &
        z_3^{\text{uw}} &= z_3^{\text{w}} + m_z N_z .
\end{alignat*}
These corrections must then be mapped into the final coordinate system by applying all subsequent transformations:
\begin{align*}
    \mathbf M_5 \mathbf M_4 \mathbf M_3 \vec x_3^{\,\text{uw}}
    &= \mat{3}{3}{1,0,0,0,1,0,s_8,s_9,1} \mat{3}{3}{1,0,0,s_7,1,0,0,0,1} \mat{3}{3}{s_4,0,0,0,s_5,0,0,0,s_6} \left[ \mat{3}{1}{x_3^{\text{w}},y_3^{\text{w}},z_3^{\text{w}}} + \mat{3}{1}{m_x N_x,m_y N_y,m_z N_z} \right]  \\
    &= \mat{3}{1}{x_5^{\text{w}},y_5^{\text{uw}_4},z_5^{\text{uw}_{5,4}}} 
    + \mat{3}{1}{s_4 m_xN_x, s_5 m_yN_y + s_7 s_4 m_xN_x, s_6 m_zN_z + s_9 s_5 m_y N_y + \left(s_8 + s_9 s_7\right) s_4 m_xN_x},
\end{align*}
resulting in the shifts
\begin{align*}
    x_5^{\text{uw}_T} &= x_5^{\text{w}} + s_4 m_xN_x, \\
    y_5^{\text{uw}_{4,T}} &= y_5^{\text{uw}_{4}} + (s_5 m_yN_y + s_7 s_4 m_xN_x) ,\\
    z_5^{\text{uw}_{5,4,T}} &= z_5^{\text{uw}_{5,4}} + (s_6 m_zN_z + s_9 s_5 m_y N_y + (s_8 + s_9 s_7) s_4 m_xN_x).
\end{align*}\\

\subsubsection{Unwrapping of the $y$-shear $\mathbf M_2$}
As in the preceding steps, the transformations following $\mathbf M_2$ are first reversed using the results and corrections determined above. This yields
\begin{gather}
    \vec x_2^{\,\text{w}} := \mathbf M_3^{-1} \mathbf M_4^{-1}\mathbf M_5^{-1} \vec x_5^{\text{\,uw}_{5,4,T}} - \tilde{\mathbf{T}} \overset{\eqref{equ:invT}}{=} \mat{3}{1}{x_3^{\text{w}} - \tilde t_1, y_3^{\text{w}} - \tilde t_2, z_3^{\text{w}} - \tilde t_3} + \mat{3}{1}{m_xN_x, m_yN_y, m_zN_z}, \nonumber \\
    \mathbf M_2^{-1} \vec x_2^{\,\text{w}} = \mat{3}{3}{1,0,0,0,1,-s_3,0,0,1} \mat{3}{1}{x_2^{\text{w}},y_2^{\text{w}},z_2^{\text{w}}} 
    = \mat{3}{1}{x_2^{\text{w}},y_2^{\text{w}} - s_3 z_2^{\text{w}}, z_2^{\text{w}}}. \label{equ:invM2}
\end{gather}
The unwrapping is performed similarly to the previous steps by
\begin{align*}
    m_2 &= -\left \lfloor \frac{(y_2^{\text{w}} - s_3 z_2^{\text{w}}) - y_{\min}}{N_y} \right \rfloor, \\
    y_2^{\text{uw}} &= y_2^{\text{w}} + m_2N_y.
\end{align*}
The resulting shifts must then again be propagated to the final coordinate system by applying the subsequent transformations
\begin{align*}
    \mathbf M_5 \mathbf M_4 \mathbf M_3 \left[ \vec x_2^{\,\text{uw}} + \tilde{\mathbf T} \right]
    &= \mat{3}{3}{1,0,0,0,1,0,s_8,s_9,1} \mat{3}{3}{1,0,0,s_7,1,0,0,0,1} \mat{3}{3}{s_4,0,0,0,s_5,0,0,0,s_6} \left[ \mat{3}{1}{x_2^{\text{w}},y_2^{\text{w}},z_2^{\text{w}}} + \mat{3}{1}{0,m_2N_y,0} + \mat{3}{1}{\tilde t_1, \tilde t_2, \tilde t_3} \right] \\
    &= \mat{3}{1}{x_5^{\text{uw}_T}, y_5^{\text{uw}_{4,T}}, z_5^{\text{uw}_{5,4,T}}} + \mat{3}{1}{0,s_5m_2N_y,s_9s_5m_2N_y}.
\end{align*}
This results in the corrections to the final $y$- and $z$-coordinates:
\begin{align*}
    y_5^{\text{uw}_{4,T,2}} &= y_5^{\text{uw}_{4,T}} + s_5 m_2N_y, \\
    z_5^{\text{uw}_{5,4,T,2}} &= z_5^{\text{uw}_{5,4,T}} + s_9s_5m_2N_y.
\end{align*} \\

\subsubsection{Unwrapping of the $x$-shear $\mathbf M_1$}
Reversing all transformations up to $\mathbf M_2$ and applying the corrections determined above gives
\begin{gather*}
    \vec x_1^{\,\text{w}} := \mathbf M_2^{-1} \left[ \mathbf M_3^{-1} \mathbf M_4^{-1}\mathbf M_5^{-1} \vec x_5^{\text{\,uw}_{5,4,T,2}} - \tilde{\mathbf{T}} \right] 
    \overset{\eqref{equ:invM2}}{=} \mat{3}{1}{x_2^{\text{w}},y_2^{\text{w}} - s_3 z_2^{\text{w}}, z_2^{\text{w}}} + \mat{3}{1}{0,m_2N_y,0}, \\
    \mathbf{M}_1^{-1}  \vec x_1^{\,\text{w}} = \mat{3}{3}{1,-s_1,-s_2,0,1,0,0,0,1} \mat{3}{1}{x_1^{\text{w}}, y_1^{\text{w}}, z_1^{\text{w}}} = 
    \mat{3}{1}{x_1^{\text{w}} - s_1 y_1^{\text{w}} - s_2 z_1^{\text{w}}, y_1^{\text{w}}, z_1^{\text{w}}}.
\end{gather*}
The corresponding unwrapping shift is then determined as
\begin{align*}
     m_1 &= -\left \lfloor \frac{(x_1^{\text{w}} - s_1 y_1^{\text{w}} - s_2 z_1^{\text{w}}) - x_{\min}}{N_x} \right \rfloor, \\
    x_1^{\text{uw}} &= x_1^{\text{w}} + m_1N_x.
\end{align*}
This correction is then again propagated to the final coordinate system by 
\begin{align*}
     \mathbf M_5 \mathbf M_4 \mathbf M_3 \left[ \mathbf M_2 \vec x_1^{\,\text{uw}} + \tilde{\mathbf T} \right]
    &= \mat{3}{3}{1,0,0,0,1,0,s_8,s_9,1} \mat{3}{3}{1,0,0,s_7,1,0,0,0,1} \mat{3}{3}{s_4,0,0,0,s_5,0,0,0,s_6} \left[ \mat{3}{3}{1,0,0,0,1,s_3,0,0,1} \left[ \mat{3}{1}{x_1^{\text{w}},y_1^{\text{w}},z_1^{\text{w}}} + \mat{3}{1}{m_1N_x,0,0} \right] + \mat{3}{1}{\tilde t_1, \tilde t_2, \tilde t_3} \right] \\
    &= \mat{3}{1}{x_5^{\text{uw}_T}, y_5^{\text{uw}_{4,T,2}}, z_5^{\text{uw}_{5,4,T,2}}} + \mat{3}{1}{s_4m_1N_x, s_7 s_4 m_1 N_x, (s_8 + s_9 s_7) s_4 m_1 N_x}.
\end{align*}
This results in the following final unwrapping step to the final coordinates:
\begin{align*}
    x_5^{\text{uw}_{T,1}} &= x_5^{\text{uw}_{T}} + s_4 m_1N_x, \\
    y_5^{\text{uw}_{4,T,2,1}} &= y_5^{\text{uw}_{4,T,2}} + s_7 s_4 m_1 N_x ,\\
    z_5^{\text{uw}_{5,4,T,2,1}} &= z_5^{\text{uw}_{5,4,T,2}} + (s_8 + s_9 s_7) s_4 m_1 N_x.
\end{align*} 

\subsection*{Summary}
Collecting all unwrapping shifts introduced throughout the individual transformation steps yields the final unwrapped coordinates
\begin{align*}
    x_5^{\text{uw}} &= x_5^{\text{w}} 
    + s_4 m_x N_x + s_4 m_1 N_x,\\
    y_5^{\text{uw}} &= y_5^{\text{w}} 
    + m_4 s_5 N_y + (s_5 m_y N_y + s_7 s_4 m_x N_x) + s_5 m_2 N_y + s_7 s_4 m_1 N_x,\\
    z_5^{\text{uw}} &= z_5^{\text{w}} 
    + m_5 s_6 N_z + s_9 m_4 s_5 N_y + (s_6 m_z N_z + s_9 s_5 m_y N_y + (s_8 + s_9 s_7) s_4 m_x N_x) + s_9 s_5 m_2 N_y + (s_8 + s_9 s_7) s_4 m_1 N_x.
\end{align*}

\noindent Each term represents the contribution of an unwrapping shift introduced at a specific stage of the transformation sequence. %The final unwrapped coordinates are obtained directly from the wrapped coordinates by adding the accumulated corrections from all transformation steps.\\
This formulation provides a compact representation of the complete unwrapping procedure and can be applied after determining the individual wrapping multiplicities $m_x$, $m_y$, $m_z$, $m_1$, $m_2$, $m_4$, and $m_5$.

% \makeatletter
% \let\oldthebibliography\thebibliography
% \let\endoldthebibliography\endthebibliography
% \renewenvironment{thebibliography}[1]
%   {\oldthebibliography{#1}%
%    \setcounter{enumiv}{8}}
%   {\endoldthebibliography}
% \makeatother

% \bibliographystyle{IEEEtran}
% \bibliography{references}

% \end{document}

\end{document}